\documentclass[11pt,a4paper]{article}
\usepackage[margin=1in]{geometry}
\usepackage{graphicx,xcolor,amsmath,amssymb,amsthm}
\usepackage[T1]{fontenc}
\usepackage{lmodern}
\usepackage{caption}
\usepackage{tikz}
\usetikzlibrary{arrows.meta,calc,positioning,patterns}
\usepackage[hidelinks]{hyperref}
\graphicspath{{figures/}}
\usepackage[numbers,sort&compress]{natbib}% Elsevier numbered citations
\usepackage{stackrel} 
\usepackage{bm}
\usepackage{upgreek}
\usepackage{tabularx}
\usepackage{xurl}

\def\##1{{\bf #1}}
\def\=#1{\underline{\underline #1}}
\def\^#1{{\rR}eve{#1}}

\def\.{\mbox{ \tiny{$^\bullet$} }}

\def\ux{\hat{\#x}}
\def\uy{\hat{\#y}}
\def\uz{\hat{\#z}}

\def\muo{\mu_{\scriptscriptstyle 0}}
\def\epso{\eps_{\scriptscriptstyle 0}}
\def\etao{\eta_{\scriptscriptstyle 0}}
\def\lambdao{\lambda_{\scriptscriptstyle 0}}
\def\ko{k_{\scriptscriptstyle 0}}

 \def\eps{\varepsilon}
\def\epsa{\eps_{\rm a}}
\def\epsb{\eps_{\rm b}}
\def\epsc{\eps_{\rm c}}

\def\le{\left(}
\def\ri{\right)}
\def\les{\left[}
\def\ris{\right]}
\def\lec{\left\{}
\def\ric{\right\}}

\def\SImu{\ensuremath{\upmu}}

\newcommand{\fraz}{\displaystyle\frac}

\def\aal{a_{\rm L}}
\def\aar{a_{\rm R}}
\def\bbl{r_{\rm L}}
\def\bbr{r_{\rm R}}
\def\ccl{t_{\rm L}}
\def\ccr{t_{\rm R}}

\def\rLL{r_{\rm LL}}
\def\rLR{r_{\rm LR}}
\def\rRL{r_{\rm RL}}
\def\rRR{r_{\rm RR}}
\def\tLL{t_{\rm LL}}
\def\tLR{t_{\rm LR}}
\def\tRL{t_{\rm RL}}
\def\tRR{t_{\rm RR}}

\def\RLL{R_{\rm LL}}
\def\RLR{R_{\rm LR}}
\def\RRL{R_{\rm RL}}
\def\RRR{R_{\rm RR}}
\def\TLL{T_{\rm LL}}
\def\TLR{T_{\rm LR}}
\def\TRL{T_{\rm RL}}
\def\TRR{T_{\rm RR}}

 \def\TL{T_{\rm L}}
\def\TR{T_{\rm R}}
 \def\RL{R_{\rm L}}
\def\RR{R_{\rm R}}

\def\thetainc{\theta_{\rm inc}}
\def\phiinc{\phi_{\rm inc}}

\def\szero{s_0}
\def\sone{s_1}
\def\stwo{s_2}
\def\sthree{s_3}

\def\sinczero{s_0^{\rm inc}}
\def\sincone{s_1^{\rm inc}}
\def\sinctwo{s_2^{\rm inc}}
\def\sincthree{s_3^{\rm inc}}

\def\alphainc{\alpha_{\rm inc}}
\def\betainc{\beta_{\rm inc}}

\def\srefzero{s_0^{\rm ref}}
\def\srefone{s_1^{\rm ref}}
\def\sreftwo{s_2^{\rm ref}}
\def\srefthree{s_3^{\rm ref}}

\def\alpharef{\alpha_{\rm ref}}
\def\betaref{\beta_{\rm ref}}

\def\strazero{s_0^{\rm tr}}
\def\straone{s_1^{\rm tr}}
\def\stratwo{s_2^{\rm tr}}
\def\strathree{s_3^{\rm tr}}

\def\alphatra{\alpha_{\rm tr}}
\def\betatra{\beta_{\rm tr}}

\def\Arg{{\rm Arg}}

\def\sp{\#s}

\def\Ei{\#E_{\rm inc}(\#r)}
\def\Hi{\#H_{\rm inc}(\#r)}
\def\Er{\#E_{\rm ref}(\#r)}
\def\Hr{\#H_{\rm ref}(\#r)}
\def\Et{\#E_{\rm tr}(\#r)}
\def\Ht{\#H_{\rm tr}(\#r)}

\def\Re{{\rm Re}}
\def\Im{{\rm Im}}

\def\bpsis{\les\underline{\psi}^{\rm s}\ris}
\def\bpsia{\les\underline{\psi}^{\rm a}\ris}

\def\bpsisone{\les\underline{\psi}^{\rm s}_1\ris}
\def\bpsistwo{\les\underline{\psi}^{\rm s}_2\ris}

\def\bpsiaone{\les\underline{\psi}^{\rm a}_1\ris}
\def\bpsiatwo{\les\underline{\psi}^{\rm a}_2\ris}

\def\Psis{\Psi^{\rm s}}

\def\tpsi{{\tilde \psi}}
\def\bpsipq{\les\underline{\tpsi}^{(p,q)}\ris}

\def\bpsipqone{\les\underline{\tpsi}^{(p,q)}_1\ris}
\def\bpsipqtwo{\les\underline{\tpsi}^{(p,q)}_2\ris}

\def\tupsilon{{\tilde\upsilon}}
\def\tPsi{{\tilde\Psi}}

\def\Psipqonetwo{\Psi^{\left(p,q\right)}_{12}}

\newcommand{\twistm}[1]{\varphi_{#1}}% twist angle of the #1th CSTF

\def\taus{\tau^{\rm s}}
\def\taua{\tau^{\rm a}}
\def\rhos{\rho^{\rm s}}
\def\rhoa{\rho^{\rm a}}
\def\Dtr{\Delta^{\rm tr}}
\def\Dref{\Delta^{\rm ref}}
\def\upsilontaua{\upsilon_\tau^{\rm a}}
\def\upsilontaus{\upsilon_\tau^{\rm s}}
\def\upsilonrhoa{\upsilon_\rho^{\rm a}}
\def\upsilonrhos{\upsilon_\rho^{\rm s}}

\def\bpsisinc{\les\underline{\psi}^{\rm s}_{\rm inc}\ris}
\def\bpsiainc{\les\underline{\psi}^{\rm a}_{\rm inc}\ris}
\def\bpsistra{\les\underline{\psi}^{\rm s}_{\rm tr}\ris}
\def\bpsiatra{\les\underline{\psi}^{\rm a}_{\rm tr}\ris}
\def\bpsisref{\les\underline{\psi}^{\rm s}_{\rm ref}\ris}
\def\bpsiaref{\les\underline{\psi}^{\rm a}_{\rm ref}\ris}

\def\upsilonpqonetwo{\tupsilon^{\left(p,q\right)}_{12}}

\def\Psiaonetwo{\Psi^{\rm a}_{12}}
\def\Psisonetwo{\Psi^{\rm s}_{12}}

\def\epsloc{\=\eps_{\rm loc}}
\def\Sz{\=S_{\,z}}
\def\Sy{\=S_{\,y}}
\def\fvec{\les\underline{f}(z)\ris}
\def\matK{\les\#K\ris}
\def\matM{\les\#M\ris}
\def\matP{\les\#P(z)\ris}

\def\inc{_{\rm inc}}
\def\refl{_{\rm ref}}
\def\tr{_{\rm tr}}

\begin{document}

\title{Nanoscale architecture and geometric phases}

\author{Akhlesh Lakhtakia\thanks{E-mail: \url{akhlesh@psu.edu}} and Abdul Rehman\\[4pt]
\small Department of Engineering Science and Mechanics\\
\small The Pennsylvania State University, University Park, PA 16802, USA}
\date{}
\maketitle
\label{chapNAGP}

\begin{abstract}
 
 Geometric phases quantify how the polarization state of a plane wave changes on reflection or transmission, complementing the measured remittances.
Pancharatnam's comparison of two plane waves on the Poincar\'e sphere yields a geodesic angle and a geometric phase.
Different choices of the Poincar\'e spinor yield symmetric, asymmetric, and double-indexed geometric phases.
Single-wavelength experiments at normal incidence have indicated that geometric phases are sensitive to the nanoscale morphology of thin films.
A stack of identical chiral sculptured thin films with twist defects was modeled with a 4$\times$4 transfer-matrix method for circularly polarized incidence.
Remittances, geodesic angles, and geometric phases were computed over wide ranges of wavelength and angle of incidence.
For cross-handed incidence, the transmission-mode geometric phases respond strongly to the presence, location, and distribution of twist defects, even when the remittances hardly change.
A $180^\circ$-twist defect is ineffectual for normal incidence.
Geometric phases thus offer an additional optical probe of nanoscale architecture.

\end{abstract}


\section{Introduction}\label{sec:intro}

In 1956, Pancharatnam \cite{Pancha1} asked a deceptively simple question: in free space,
when are two plane waves
of the same frequency but different polarization states propagating in the same direction \textit{in phase}? For two plane waves of
the same polarization state, the answer is obvious, because their electric field phasors are then
parallel to each other and the difference of their phases can be read off directly. But when the two
polarization states differ, the two electric field phasors are not parallel, and there is no
obvious way to compare their phases. Pancharatnam answered the question operationally. He
superposed the two plane waves and examined the magnitude of the time-averaged Poynting vector of the result. 
Retarding one of the two
plane waves relative to the other changes that magnitude, and the two plane waves are \textit{in phase} when
that magnitude is maximum. The amount by which one plane wave must be retarded to attain that
maximum defines the phase of that plane wave relative to the other.

Pancharatnam then represented each of the two plane waves by a location on the surface of the Poincar\'e
sphere \cite{Poincare,Deschamps,Kahr}. The relevant magnitude of the superposition turned out to depend on just two
angles: (i) the angle subtended at the center of the sphere by the shorter great-circle arc joining the
two points, and (ii) the phase that he had defined. He further found that his phase is not transitive; i.e.,
if plane wave $1$ is in phase with plane wave $2$ and plane wave $2$ is in phase with plane wave $3$,
then plane wave $3$ need not be in phase with plane wave $1$. The mismatch equals half the solid angle
subtended at the center of the Poincar\'e sphere by the spherical triangle with the locations
of the three plane waves as
vertices. Three decades later, this mismatch was recognized as an optical manifestation
\cite{Berry1987,Bhandari} of the geometric phase that had been then recently identified for quantal systems
evolving adiabatically \cite{Berry1984,Shapere}. The Pancharatnam phase has since been measured
interferometrically \cite{BS1988,Chyba} and become the basis of numerous optical devices \cite{JishaReview,ChenReview,YuReview,FarazReview,Rao2026}.

The location of a plane wave on the Poincar\'e sphere is delineated by a column 2-vector called the
\textit{Poincar\'e spinor}. Its two components represent the amplitudes of two orthogonally polarized components, often taken in a circular or linear basis. It  is defined up to an overall phase, it transforms under SU(2)-type rotations, and its physical content is naturally visualized on the Poincar\'e sphere
\cite{BW1998}. The geometry of polarization state then becomes a geometry of state space, with relative phase, ellipticity, and handedness, all represented in a unified way. This formalism  provides the natural language for the geometric phase of polarized light \cite{Pancha1,Gori1997,Bhandari,GV}.

Can Pancharatnam's conception of the geometric phase imprinted on the Poincar\'e sphere be extended? Truly, 
his conception does not need the Poincar\'e sphere, his eponymous phase arising simply from an inner product of two Poincar\'e spinors. 
These  
can be chosen in more than one way, and
each choice delivers a different geometric phase \cite{LakhtakiaAthens,DIGP}.
A similar idea underlies the electro-magnetic geometric phase
\cite{Vernon} and the Riemann--Silberstein phase \cite{Cheng} for a
spin-$1$ system (i.e., electromagnetic fields), both geometric phases
arising from an inner product of two column vectors belonging to $\mathbb{C}^4$.

Whereas the physical underpinning of  Pancharatnam's question was specific, his use of the Poincar\'e sphere is liberating. Any two plane waves in free space can be compared whether or not they occupy different
locations on the Poincar\'e sphere \cite{LakhtakiavdH}. The two plane waves can  be distinguished from each other
through the geodesic angle and the geometric phase. 

In thin-film optics, the two plane waves can be the incident and the
transmitted plane waves, or the incident and the reflected plane waves. Whereas transmittances and reflectances depend
only on the  magnitudes of the amplitudes of the transmitted and reflected plane waves relative
to that of the incident plane wave, the transmission-mode and reflection-mode
geometric phases depend also on
the phases of those amplitudes. Geometric phases should therefore complement transmittances and reflectances in
providing information on thin films.

A natural expectation is that geometric phases  should be very sensitive to nanoscale
morphology. Recent
single-wavelength experiments for normal incidence have borne out this
expectation: the transmission-mode geometric phase was shown to differ between a columnar thin film (CTF) and a chiral
sculptured thin film (CSTF) \cite{Das} as well as between two CSTFs with different structural periods \cite{Mandal}. Theory indicates that the
transmission-mode geometric phase of a CSTF bears a signature of the circular Bragg phenomenon \cite{Lakh2024josab,LakhCBPupdated}. Also, theory indicates
 that a central twist defect and a central layer defect in a CSTF yield similar transmittance spectrums but different geometric
phases \cite{Lakh2024pra}. 

The connection between nanoscale morphology and geometric phases is investigated in this chapter
through a systematic analysis of twist defects in CSTFs.
The plan of this chapter is as follows. Section~\ref{sec:PP} introduces the Poincar\'e sphere,
recounts how Pancharatnam compared two plane waves through the geodesic angle and the
Pancharatnam phase, and then defines the symmetric geometric phase, the double-indexed geometric
phase, and the asymmetric geometric phase.
Section~\ref{sec:morph} reviews experimental and theoretical evidence of the sensitivity of geometric phases to nanoscale morphology.
Section~\ref{sec:bvp} sets up the boundary-value problem for a stack of CSTFs separated by twist defects, and defines the geometric phases and the geodesic angles of the
reflected and transmitted plane waves. Numerical results are presented in Sec.~\ref{sec:nr}, and
concluding remarks in Sec.~\ref{sec:cr}.

An $ \exp(-i \omega t)$  dependence on time $t$ is implicit, where $ \omega$ is the angular frequency and $i=\sqrt{-1}$.
With $ \epso$ and $\muo$, respectively,
denoting the permittivity and permeability  of free space,
the free-space wavenumber is denoted by $\ko
= \omega \sqrt{\epso \muo}$,  $\lambdao=2\pi/\ko$ is the free-space
wavelength, and $\etao=\sqrt{\muo/\epso}$ is the intrinsic impedance of free space.
Vectors are in boldface
 and unit vectors are additionally decorated by a caret on top. Dyadics \cite{Chen} are double underlined.
 Column vectors are underlined and enclosed in square brackets. Matrixes are in boldface and enclosed in square brackets. The asterisk $(^\ast)$ denotes the complex conjugate,
 the superscript $^T$ denotes the transpose,
 and the dagger $(^\dag)$ denotes the conjugate transpose. The Cartesian coordinate system $(x,y,z)$ with unit vectors $\ux$, $\uy$, and $\uz$ is adopted.

\section{The Poincar\'e sphere, geodesic angle, and geometric phases}\label{sec:PP}

\subsection{Plane-wave representation on the Poincar\'e sphere}\label{sec:PS}
The electric  field phasor associated with a uniform plane
wave propagating in free space (i.e., vacuum) with its wave vector making an angle $\theta \in[0,\pi/2)$
with respect to the  $+z$ axis and  an angle $\phi\in[0,2\pi)$  with respect
to the $x$ axis in the $xy$ plane, is   represented as \cite{STFbook}
\begin{align}
\#E^\pm(\#r)&= \pm\les \frac{\le i\sp - \#p_\pm \ri}{\sqrt{2}} \, \aal^\pm -\, \frac{\le i\sp +\#p_\pm
\ri}{\sqrt{2}} \, \aar^\pm \ris
\Phi(x,y)  \exp{\left({\pm}i\ko z{\cos\theta}\right)}\,,
 \label{eqE-circ}
\end{align}
with
 \begin{equation}
 \label{eq-kappa-s-p}
 \left.\begin{array}{l}
 \sp=-\ux\sin\phi + \uy \cos\phi \\[5pt]
\#p_\pm=\mp\le \ux \cos\phi + \uy \sin\phi \ri \cos{\theta}
 + \uz \sin{\theta}\\[5pt]
 \Phi(x,y)=\exp{\les i\ko \le x\cos\phi + y\sin\phi \ri\sin\theta
\ris}
\end{array}
\right\}
\, .
\end{equation}
The amplitudes  of the
left-  and  the
 right-circularly polarized (LCP and RCP)  components  are denoted by
$\aal^\pm\in\mathbb{C}$ and
$\aar^\pm\in\mathbb{C}$, respectively, in Eq.~(\ref{eqE-circ}).  The upper signs are to be used for the up-going plane wave
and the lower signs for the down-going plane wave, with respect to the $+z$ axis.

\begin{figure}[t]
\centering
\begin{tikzpicture}[line cap=round]
\begin{scope}
\draw[thick] (0,0) circle (1.6);
\draw[thin] (-1.600,0.000) -- (-1.598,-0.029) -- (-1.591,-0.057) -- (-1.580,-0.086) -- (-1.565,-0.114) -- (-1.545,-0.142) -- (-1.522,-0.169) -- (-1.494,-0.196) -- (-1.462,-0.223) -- (-1.426,-0.248) -- (-1.386,-0.274) -- (-1.342,-0.298) -- (-1.294,-0.322) -- (-1.243,-0.344) -- (-1.189,-0.366) -- (-1.131,-0.387) -- (-1.071,-0.407) -- (-1.007,-0.425) -- (-0.940,-0.443) -- (-0.871,-0.459) -- (-0.800,-0.474) -- (-0.726,-0.488) -- (-0.651,-0.500) -- (-0.573,-0.511) -- (-0.494,-0.520) -- (-0.414,-0.529) -- (-0.333,-0.535) -- (-0.250,-0.540) -- (-0.167,-0.544) -- (-0.084,-0.546) -- (0.000,-0.547) -- (0.084,-0.546) -- (0.167,-0.544) -- (0.250,-0.540) -- (0.333,-0.535) -- (0.414,-0.529) -- (0.494,-0.520) -- (0.573,-0.511) -- (0.651,-0.500) -- (0.726,-0.488) -- (0.800,-0.474) -- (0.871,-0.459) -- (0.940,-0.443) -- (1.007,-0.425) -- (1.071,-0.407) -- (1.131,-0.387) -- (1.189,-0.366) -- (1.243,-0.344) -- (1.294,-0.322) -- (1.342,-0.298) -- (1.386,-0.274) -- (1.426,-0.248) -- (1.462,-0.223) -- (1.494,-0.196) -- (1.522,-0.169) -- (1.545,-0.142) -- (1.565,-0.114) -- (1.580,-0.086) -- (1.591,-0.057) -- (1.598,-0.029) -- (1.600,0.000);
\draw[thin,dashed] (1.600,0.000) -- (1.598,0.029) -- (1.591,0.057) -- (1.580,0.086) -- (1.565,0.114) -- (1.545,0.142) -- (1.522,0.169) -- (1.494,0.196) -- (1.462,0.223) -- (1.426,0.248) -- (1.386,0.274) -- (1.342,0.298) -- (1.294,0.322) -- (1.243,0.344) -- (1.189,0.366) -- (1.131,0.387) -- (1.071,0.407) -- (1.007,0.425) -- (0.940,0.443) -- (0.871,0.459) -- (0.800,0.474) -- (0.726,0.488) -- (0.651,0.500) -- (0.573,0.511) -- (0.494,0.520) -- (0.414,0.529) -- (0.333,0.535) -- (0.250,0.540) -- (0.167,0.544) -- (0.084,0.546) -- (-0.000,0.547) -- (-0.084,0.546) -- (-0.167,0.544) -- (-0.250,0.540) -- (-0.333,0.535) -- (-0.414,0.529) -- (-0.494,0.520) -- (-0.573,0.511) -- (-0.651,0.500) -- (-0.726,0.488) -- (-0.800,0.474) -- (-0.871,0.459) -- (-0.940,0.443) -- (-1.007,0.425) -- (-1.071,0.407) -- (-1.131,0.387) -- (-1.189,0.366) -- (-1.243,0.344) -- (-1.294,0.322) -- (-1.342,0.298) -- (-1.386,0.274) -- (-1.426,0.248) -- (-1.462,0.223) -- (-1.494,0.196) -- (-1.522,0.169) -- (-1.545,0.142) -- (-1.565,0.114) -- (-1.580,0.086) -- (-1.591,0.057) -- (-1.598,0.029) -- (-1.600,0.000);
\draw[->,gray] (0,0) -- (-1.790,-0.874) node[below left,black] {\small $s_1/s_0$};
\draw[->,gray] (0,0) -- (1.900,-0.455) node[right,black] {\small $s_2/s_0$};
\draw[->,gray] (0,0) -- (0.000,2.180) node[above,black] {\small $s_3/s_0$};
\fill (0.000,1.504) circle (1.2pt) node[above right=-1pt] {\scriptsize RCP};
\fill (0.000,-1.504) circle (1.2pt) node[below right=-1pt] {\scriptsize LCP};
\fill (0,0) circle (0.8pt);
\draw[dashed] (0,0) -- (0.918,-0.448);
\draw (0,0) -- (0.752,0.495);
\draw[thin] (0.918,-0.448) -- (0.917,-0.409) -- (0.916,-0.369) -- (0.915,-0.329) -- (0.913,-0.289) -- (0.910,-0.248) -- (0.906,-0.208) -- (0.902,-0.167) -- (0.898,-0.126) -- (0.892,-0.085) -- (0.886,-0.044) -- (0.880,-0.003) -- (0.873,0.038) -- (0.865,0.079) -- (0.857,0.120) -- (0.848,0.161) -- (0.838,0.202) -- (0.828,0.243) -- (0.818,0.283) -- (0.807,0.323) -- (0.795,0.364) -- (0.782,0.403) -- (0.770,0.443) -- (0.756,0.482) -- (0.742,0.521) -- (0.728,0.560) -- (0.713,0.598) -- (0.698,0.636) -- (0.682,0.673) -- (0.666,0.710) -- (0.649,0.746) -- (0.632,0.782) -- (0.614,0.817) -- (0.596,0.852) -- (0.578,0.886) -- (0.559,0.920) -- (0.539,0.953) -- (0.520,0.985) -- (0.500,1.017) -- (0.480,1.048) -- (0.459,1.078) -- (0.438,1.107) -- (0.417,1.136) -- (0.395,1.164) -- (0.373,1.191) -- (0.351,1.218) -- (0.329,1.243) -- (0.306,1.268) -- (0.284,1.291) -- (0.261,1.314) -- (0.238,1.336) -- (0.214,1.357) -- (0.191,1.377) -- (0.167,1.397) -- (0.144,1.415) -- (0.120,1.432) -- (0.096,1.448) -- (0.072,1.464) -- (0.048,1.478) -- (0.024,1.491) -- (0.000,1.504);
\draw[->] (-0.551,-0.269) -- (-0.535,-0.273) -- (-0.518,-0.276) -- (-0.502,-0.280) -- (-0.485,-0.283) -- (-0.468,-0.287) -- (-0.451,-0.290) -- (-0.433,-0.293) -- (-0.416,-0.296) -- (-0.398,-0.299) -- (-0.380,-0.301) -- (-0.362,-0.304) -- (-0.344,-0.307) -- (-0.326,-0.309) -- (-0.307,-0.311) -- (-0.289,-0.313) -- (-0.270,-0.315) -- (-0.251,-0.317) -- (-0.232,-0.319) -- (-0.213,-0.320) -- (-0.194,-0.322) -- (-0.175,-0.323) -- (-0.156,-0.324) -- (-0.136,-0.325) -- (-0.117,-0.326) -- (-0.098,-0.327) -- (-0.078,-0.327) -- (-0.059,-0.328) -- (-0.039,-0.328) -- (-0.020,-0.328) -- (0.000,-0.328) -- (0.020,-0.328) -- (0.039,-0.328) -- (0.059,-0.328) -- (0.078,-0.327) -- (0.098,-0.327) -- (0.117,-0.326) -- (0.136,-0.325) -- (0.156,-0.324) -- (0.175,-0.323) -- (0.194,-0.322) -- (0.213,-0.320) -- (0.232,-0.319) -- (0.251,-0.317) -- (0.270,-0.315) -- (0.289,-0.313) -- (0.307,-0.311) -- (0.326,-0.309) -- (0.344,-0.307) -- (0.362,-0.304) -- (0.380,-0.301) -- (0.398,-0.299) -- (0.416,-0.296) -- (0.433,-0.293) -- (0.451,-0.290) -- (0.468,-0.287) -- (0.485,-0.283) -- (0.502,-0.280) -- (0.518,-0.276) -- (0.535,-0.273) -- (0.551,-0.269) node[pos=0.5,below=2pt] {\small $\alpha$};
\draw[->] (0.688,-0.336) -- (0.688,-0.325) -- (0.688,-0.313) -- (0.688,-0.302) -- (0.688,-0.290) -- (0.687,-0.278) -- (0.687,-0.267) -- (0.687,-0.255) -- (0.686,-0.243) -- (0.685,-0.232) -- (0.685,-0.220) -- (0.684,-0.208) -- (0.683,-0.196) -- (0.682,-0.184) -- (0.681,-0.173) -- (0.680,-0.161) -- (0.679,-0.149) -- (0.678,-0.137) -- (0.677,-0.125) -- (0.675,-0.113) -- (0.674,-0.101) -- (0.673,-0.089) -- (0.671,-0.077) -- (0.670,-0.065) -- (0.668,-0.053) -- (0.666,-0.041) -- (0.664,-0.029) -- (0.662,-0.017) -- (0.661,-0.006) -- (0.659,0.006) -- (0.656,0.018) -- (0.654,0.030) -- (0.652,0.042) -- (0.650,0.054) -- (0.647,0.066) -- (0.645,0.078) -- (0.643,0.090) -- (0.640,0.102) -- (0.637,0.114) -- (0.635,0.126) -- (0.632,0.138) -- (0.629,0.150) -- (0.626,0.162) -- (0.623,0.174) -- (0.620,0.185) -- (0.617,0.197) -- (0.614,0.209) -- (0.611,0.221) -- (0.608,0.233) -- (0.604,0.244) -- (0.601,0.256) -- (0.598,0.268) -- (0.594,0.279) -- (0.590,0.291) -- (0.587,0.303) -- (0.583,0.314) -- (0.579,0.326) -- (0.576,0.337) -- (0.572,0.349) -- (0.568,0.360) -- (0.564,0.371);
\node at (0.856,0.018) {\small $\beta$};
\fill[red] (0.752,0.495) circle (1.6pt);
\node at (0,-2.25) {(a)};
\end{scope}
\begin{scope}[xshift=5.2cm]
\draw[thick] (0,0) circle (1.6);
\draw[thin] (-1.600,0.000) -- (-1.598,-0.029) -- (-1.591,-0.057) -- (-1.580,-0.086) -- (-1.565,-0.114) -- (-1.545,-0.142) -- (-1.522,-0.169) -- (-1.494,-0.196) -- (-1.462,-0.223) -- (-1.426,-0.248) -- (-1.386,-0.274) -- (-1.342,-0.298) -- (-1.294,-0.322) -- (-1.243,-0.344) -- (-1.189,-0.366) -- (-1.131,-0.387) -- (-1.071,-0.407) -- (-1.007,-0.425) -- (-0.940,-0.443) -- (-0.871,-0.459) -- (-0.800,-0.474) -- (-0.726,-0.488) -- (-0.651,-0.500) -- (-0.573,-0.511) -- (-0.494,-0.520) -- (-0.414,-0.529) -- (-0.333,-0.535) -- (-0.250,-0.540) -- (-0.167,-0.544) -- (-0.084,-0.546) -- (0.000,-0.547) -- (0.084,-0.546) -- (0.167,-0.544) -- (0.250,-0.540) -- (0.333,-0.535) -- (0.414,-0.529) -- (0.494,-0.520) -- (0.573,-0.511) -- (0.651,-0.500) -- (0.726,-0.488) -- (0.800,-0.474) -- (0.871,-0.459) -- (0.940,-0.443) -- (1.007,-0.425) -- (1.071,-0.407) -- (1.131,-0.387) -- (1.189,-0.366) -- (1.243,-0.344) -- (1.294,-0.322) -- (1.342,-0.298) -- (1.386,-0.274) -- (1.426,-0.248) -- (1.462,-0.223) -- (1.494,-0.196) -- (1.522,-0.169) -- (1.545,-0.142) -- (1.565,-0.114) -- (1.580,-0.086) -- (1.591,-0.057) -- (1.598,-0.029) -- (1.600,0.000);
\draw[thin,dashed] (1.600,0.000) -- (1.598,0.029) -- (1.591,0.057) -- (1.580,0.086) -- (1.565,0.114) -- (1.545,0.142) -- (1.522,0.169) -- (1.494,0.196) -- (1.462,0.223) -- (1.426,0.248) -- (1.386,0.274) -- (1.342,0.298) -- (1.294,0.322) -- (1.243,0.344) -- (1.189,0.366) -- (1.131,0.387) -- (1.071,0.407) -- (1.007,0.425) -- (0.940,0.443) -- (0.871,0.459) -- (0.800,0.474) -- (0.726,0.488) -- (0.651,0.500) -- (0.573,0.511) -- (0.494,0.520) -- (0.414,0.529) -- (0.333,0.535) -- (0.250,0.540) -- (0.167,0.544) -- (0.084,0.546) -- (-0.000,0.547) -- (-0.084,0.546) -- (-0.167,0.544) -- (-0.250,0.540) -- (-0.333,0.535) -- (-0.414,0.529) -- (-0.494,0.520) -- (-0.573,0.511) -- (-0.651,0.500) -- (-0.726,0.488) -- (-0.800,0.474) -- (-0.871,0.459) -- (-0.940,0.443) -- (-1.007,0.425) -- (-1.071,0.407) -- (-1.131,0.387) -- (-1.189,0.366) -- (-1.243,0.344) -- (-1.294,0.322) -- (-1.342,0.298) -- (-1.386,0.274) -- (-1.426,0.248) -- (-1.462,0.223) -- (-1.494,0.196) -- (-1.522,0.169) -- (-1.545,0.142) -- (-1.565,0.114) -- (-1.580,0.086) -- (-1.591,0.057) -- (-1.598,0.029) -- (-1.600,0.000);
\draw[->,gray] (0,0) -- (-1.790,-0.874) node[below left,black] {\small $s_1/s_0$};
\draw[->,gray] (0,0) -- (1.900,-0.455) node[right,black] {\small $s_2/s_0$};
\draw[->,gray] (0,0) -- (0.000,2.180) node[above,black] {\small $s_3/s_0$};
\fill (0.000,1.504) circle (1.2pt) node[above right=-1pt] {\scriptsize RCP};
\fill (0.000,-1.504) circle (1.2pt) node[below right=-1pt] {\scriptsize LCP};
\fill (0,0) circle (0.8pt);
\draw (0,0) -- (-1.232,0.219);
\draw (0,0) -- (0.800,0.790);
\draw[thick,red] (-1.232,0.219) -- (-1.208,0.238) -- (-1.184,0.256) -- (-1.159,0.274) -- (-1.133,0.292) -- (-1.107,0.310) -- (-1.080,0.328) -- (-1.053,0.345) -- (-1.024,0.362) -- (-0.996,0.379) -- (-0.966,0.396) -- (-0.937,0.413) -- (-0.906,0.429) -- (-0.875,0.445) -- (-0.844,0.461) -- (-0.812,0.476) -- (-0.780,0.492) -- (-0.747,0.507) -- (-0.713,0.521) -- (-0.680,0.536) -- (-0.646,0.550) -- (-0.611,0.564) -- (-0.576,0.577) -- (-0.541,0.590) -- (-0.506,0.603) -- (-0.470,0.615) -- (-0.434,0.628) -- (-0.398,0.639) -- (-0.361,0.651) -- (-0.324,0.662) -- (-0.288,0.672) -- (-0.250,0.682) -- (-0.213,0.692) -- (-0.176,0.701) -- (-0.138,0.710) -- (-0.101,0.719) -- (-0.063,0.727) -- (-0.026,0.735) -- (0.012,0.742) -- (0.049,0.749) -- (0.087,0.756) -- (0.125,0.762) -- (0.162,0.767) -- (0.199,0.772) -- (0.237,0.777) -- (0.274,0.781) -- (0.311,0.785) -- (0.348,0.788) -- (0.384,0.791) -- (0.421,0.794) -- (0.457,0.795) -- (0.493,0.797) -- (0.528,0.798) -- (0.563,0.799) -- (0.598,0.799) -- (0.633,0.798) -- (0.667,0.797) -- (0.701,0.796) -- (0.734,0.794) -- (0.767,0.792) -- (0.800,0.790);
\draw (-0.431,0.077) -- (-0.419,0.086) -- (-0.406,0.096) -- (-0.392,0.105) -- (-0.378,0.115) -- (-0.364,0.124) -- (-0.349,0.133) -- (-0.333,0.142) -- (-0.317,0.150) -- (-0.301,0.159) -- (-0.284,0.167) -- (-0.267,0.175) -- (-0.250,0.182) -- (-0.232,0.190) -- (-0.214,0.197) -- (-0.196,0.204) -- (-0.177,0.211) -- (-0.158,0.218) -- (-0.139,0.224) -- (-0.120,0.230) -- (-0.101,0.235) -- (-0.081,0.241) -- (-0.062,0.246) -- (-0.042,0.250) -- (-0.022,0.255) -- (-0.002,0.259) -- (0.017,0.262) -- (0.037,0.266) -- (0.057,0.268) -- (0.076,0.271) -- (0.096,0.273) -- (0.115,0.275) -- (0.134,0.277) -- (0.154,0.278) -- (0.172,0.279) -- (0.191,0.279) -- (0.209,0.280) -- (0.228,0.279) -- (0.245,0.279) -- (0.263,0.278) -- (0.280,0.276);
\node at (-0.178,0.417) {\small $\Delta_{12}$};
\fill[red] (-1.232,0.219) circle (1.6pt) node[below left] {\small $1$};
\fill[red] (0.800,0.790) circle (1.6pt) node[above left] {\small $2$};
\node at (0,-2.25) {(b)};
\end{scope}
\end{tikzpicture}
\caption{(a) Location of a plane wave (red dot) on the Poincar\'e sphere, specified by the longitude $\alpha$ and the latitude $\beta$. RCP plane waves are located at the north pole and LCP plane waves at the south pole. The axes are labelled by the normalized Stokes parameters $s_1/s_0$, $s_2/s_0$, and $s_3/s_0$. (b) Locations of two plane waves labelled $1$ and $2$, the geodesic (red arc) joining them, and the geodesic angle $\Delta_{12}$ subtended by that geodesic at the center of the Poincar\'e sphere.}
\label{fig:PS}
\end{figure}
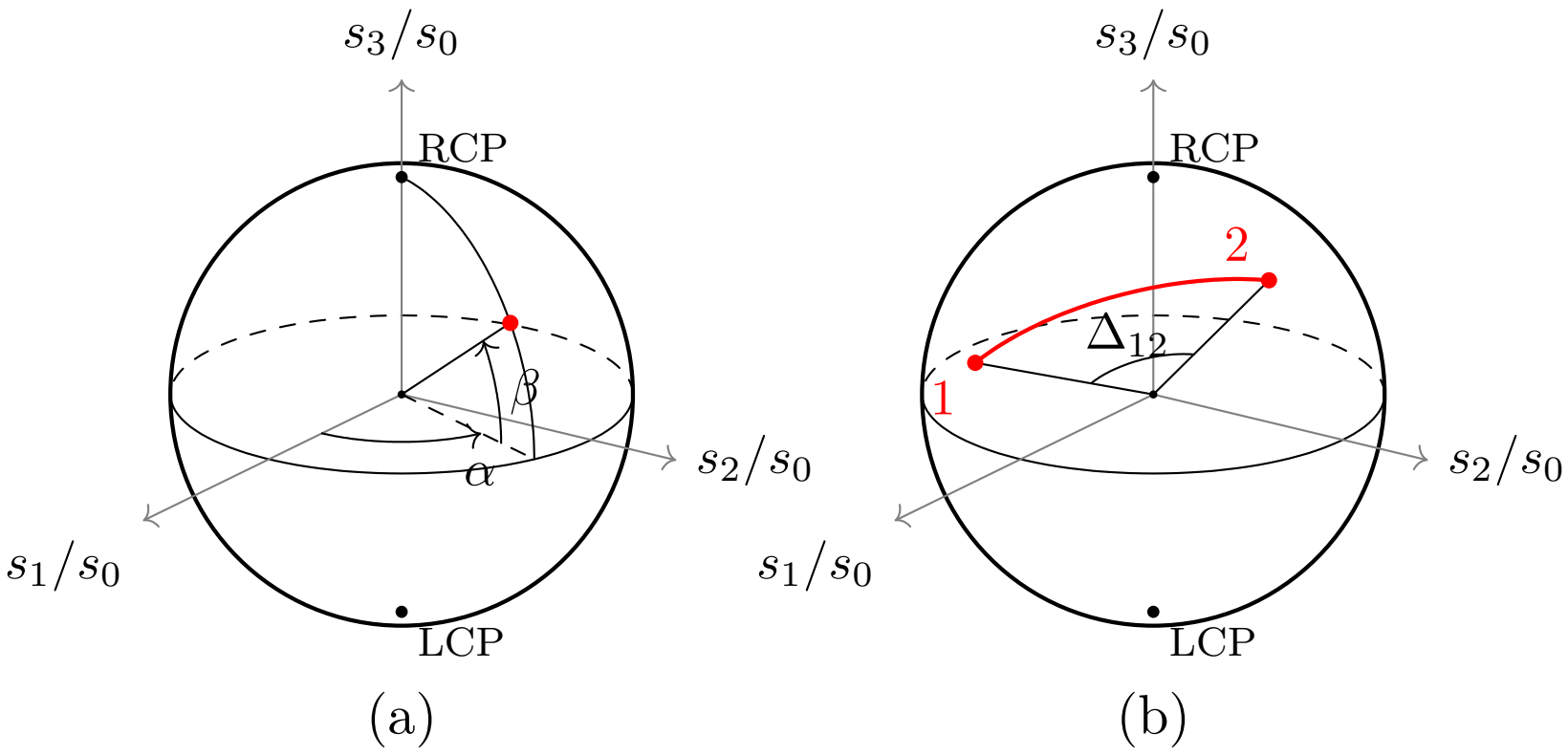

The Stokes parameters of the  plane wave are given by \cite{Jackson}
\begin{equation}
\label{Stokes}
\left.\begin{array}{ll}
\szero = \vert\aal^\pm\vert^2+\vert\aar^\pm\vert^2  \,,\quad&
\sone =2\,\Re\left(\aal^\pm\,\aar^{\pm\ast}\right) 
\\[5pt]
\stwo  =2\,\Im\left(\aal^\pm\,\aar^{\pm\ast}\right) \,,\quad&
\sthree  = \vert\aar^\pm\vert^2-\vert\aal^\pm\vert^2 
\end{array}
\right\}\,.
\end{equation}
These parameters satisfy the condition
\begin{equation}
\label{eqPS}
(\sone/\szero)^2+(\stwo/\szero)^2+(\sthree/\szero)^2=1\,,
\end{equation}
which is the equation of the surface of a unit-radius sphere called the Poincar\'e sphere after its originator \cite{Kahr}.
Accordingly, the plane wave can be located jointly by the longitude $\alpha\in[0,2\pi)$  and the latitude $\beta\in[-\pi/2,\pi/2]$  defined through the relations
\cite{Poincare,Deschamps}
\begin{equation}
\label{def-alphabeta}
\left.\begin{array}{l}
\sone=\szero\, \cos\beta\, \cos\alpha
\\[5pt]
\stwo=\szero\, \cos\beta\, \sin\alpha
\\[5pt]
\sthree=\szero\, \sin\beta
\end{array}
\right\}\,.
\end{equation}

An RCP plane wave ($\aal^\pm=0$) is located at the north pole ($\beta=\pi/2$)
and an LCP plane wave ($\aar^\pm=0$) at the south pole ($\beta=-\pi/2$) of the Poincar\'e sphere, whereas
linearly polarized plane waves are located on the equator ($\beta=0$), as shown in Fig.~\ref{fig:PS}(a). The longitude
$\alpha$ is undefined at either pole but is commonly taken to be zero at both poles.

\subsection{Pancharatnam's comparison of two plane waves}\label{novelty}
Pancharatnam   \cite{Pancha1}   studied the interference of two uniform plane waves, labelled $1$ and $2$,
propagating parallel to one another and endowed with the same frequency but possibly with different polarization states.
The component
of the time-averaged
Poynting vector of the two plane waves together in the direction of propagation turns out to be
\begin{equation}
P=P_1 + P_2 + 2\sqrt{P_1\,P_2}\, \cos\left(\frac{\Delta_{12}}{2}\right) \cos\left(\Psis_{12}\right)\,,
\label{two}
\end{equation}
where $P_1$ is the analogous quantity for plane wave $1$ alone and $P_2$ for plane wave $2$ alone.

Suppose
the  labels $1$ and $2$ are also attached to the locations of the two plane waves on the Poincar\'e sphere.
Thus $\lec\alpha_1,\beta_1\ric$ and  $\lec\alpha_2,\beta_2\ric$ describe the polarization states of
plane waves $1$ and $2$, respectively.
Then,
\begin{align}
\label{def-GA}
\Delta_{12}&=\cos^{-1}\left[\sin\beta_1\sin\beta_2+\cos\beta_1\cos\beta_2\cos\left(\alpha_1-\alpha_2\right)
\right]\in[0,\pi]
\end{align}
is  the angle subtended at the center of the Poincar\'e sphere by the shorter great-circle arc joining the locations
$1$ and $2$ on the surface of that sphere, as shown in Fig.~\ref{fig:PS}(b). This angle is the \textit{geodesic angle}. It is a measure of how far apart the polarization states of the two plane waves  are.
It is null when the two plane waves have the same polarization state, and it
equals $\pi$ when the two polarization states are orthogonal, i.e., when the two locations are antipodal.
Thus, the factor $\cos\left(\Delta_{12}/2\right)$ in Eq.~\eqref{two} quantifies the
capacity of the two plane waves to interfere: they interfere fully when $\Delta_{12}=0$ and not at all
when $\Delta_{12}=\pi$.

The angle $\Psis_{12}$ was the novelty defined by Pancharatnam as \cite{Pancha1} ``\textit{the phase advance of one   polarised beam over another} (not necessarily in the same
state of polarisation) \textit{is the amount by which its phase must be retarded relative
to the second, in order that the intensity resulting from their mutual interference
may be a maximum}.'' This angle is the \textit{Pancharatnam phase}.
According to Eq.~\eqref{two}, the two plane waves are in phase if $\Psis_{12}=0$, because $P$
is then maximum for fixed $P_1$, $P_2$, and $\Delta_{12}$.

\subsection{Symmetric Poincar\'e spinor and symmetric geometric phase}\label{sec:sGP}

The  angles $\alpha$ and $\beta$     appear in the  symmetric Poincar\'e spinor
\begin{equation}
\label{def-PS-0}
\bpsis=\les
\begin{array}{c}
\cos\left(\frac{\pi}{4}-\frac{\beta}{2}\right)\exp\left(-i\alpha/2\right)
\\[5pt]
\sin\left(\frac{\pi}{4}-\frac{\beta}{2}\right)\exp\left(i\alpha/2\right)
\end{array}
\ris\,
\end{equation}
modeled
after the Jones vector \cite{Gori1997}. With $\bpsisone$ and $\bpsistwo$ denoting
the symmetric Poincar\'e spinors of plane waves $1$ and $2$, respectively,
 the inner product
\begin{equation}
\label{def-overlap}
\upsilon_{12}= {\bpsisone}^\dag\.{\bpsistwo}
\end{equation}
is called the \textit{Pancharatnam overlap}. 
Its argument
\begin{subequations}
\begin{align}
\label{GPS2-def}
\Psis_{12}&={\rm Arg}\lec\upsilon_{12}\ric
\\[5pt]
\nonumber
&= {\rm Arg}\lec\cos\left(\frac{\alpha_1-\alpha_2}{2}\right)\cos\left(\frac{\beta_1-\beta_2}{2}\right)+\right.
\\[5pt]
&\quad \qquad \left.
i\sin\left(\frac{\alpha_1-\alpha_2}{2}\right)
\sin\left(\frac{\beta_1+\beta_2}{2}\right)\ric
\label{GPS2}
\end{align}
\end{subequations}
is the Pancharatnam phase \cite{Pancha1,Berry1987}. Since it emerges from
the symmetric Poincar\'e spinor, $\Psis_{12}$ is   the \textit{symmetric geometric phase}.
The function $\Arg$ returns values in $[0,2\pi)$, and all phase equalities involving $\Arg$ are understood modulo $(2\pi)$.
Also, $\Psis_{12}$ is undefined when $\upsilon_{12} = 0$, i.e., when the locations $1$ and $2$ are antipodal.

The geodesic angle and the symmetric geometric phase are related to each other by the identity
\begin{equation}
\label{overlap-identity}
\upsilon_{12}=\cos\left(\frac{\Delta_{12}}{2}\right) \exp\left(i\Psis_{12}\right)\,,
\end{equation}
which shows that the magnitude of the Pancharatnam overlap is fixed by the geodesic angle and its
argument by the Pancharatnam phase. Equation~\eqref{two} can thus be rewritten as
\begin{equation}
P=P_1 + P_2 + 2\sqrt{P_1\,P_2}\, \Re\lec\upsilon_{12}\ric\,.
\end{equation}

Since $\upsilon_{12}=\upsilon_{21}^\ast$, the symmetric geometric phase changes sign when the
order of comparison is reversed; i.e., $\Psis_{21}=-\Psis_{12}$. However, it is not transitive.
Consider three plane waves labelled $1$, $2$, and $3$. The symmetric geometric phase accumulated
along the closed circuit $1\to2\to3\to1$ on the Poincar\'e sphere is the Berry phase \cite{Berry1984,Berry1987}
\begin{equation}
\Psis_{1231}=\Arg\lec\upsilon_{12}\,\upsilon_{23}\,\upsilon_{31}\ric=\Psis_{12}+\Psis_{23}+\Psis_{31}\,.
\end{equation}
This quantity is one half of the solid angle 
subtended at the center of the Poincar\'e sphere by the geodesic triangle with
vertices at the locations $1$, $2$, and $3$. Thus, $\Psis_{12}+\Psis_{23}\neq\Psis_{13}$ in general,
the difference being half of that solid angle. 

\subsection{Double-indexed Poincar\'e spinor and geometric phase}\label{sec:DIGP}

The symmetric Poincar\'e spinor is not the only choice of column vector in $\mathbb{C}^2$
that can represent a location on the Poincar\'e sphere. Any spinor that has unit norm and is
uniquely specified by $\alpha$ and $\beta$ can serve the same purpose, and each choice
delivers a geometric phase of its own \cite{LakhtakiaAthens}. A two-parameter family of such spinors
is provided by the double-indexed Poincar\'e spinor \cite{DIGP}
\begin{align}
\label{def-DIPS}
\bpsipq&=\les
\begin{array}{c}
\cos\les p\left(\frac{\pi}{4}-\frac{\beta}{2}\right)\ris\exp\les i(q-1)\alpha/2\ris
\\[5pt]
\sin\les p\left(\frac{\pi}{4}-\frac{\beta}{2}\right)\ris\exp\les i(q+1)\alpha/2\ris
\end{array}
\ris\,,
\end{align}
where the indexes $p\in\mathbb{R}$ and $q\in\mathbb{R}$. The
index $p$ rescales the polar angle $(\pi/2-\beta)$ of the location on the Poincar\'e sphere,
whereas the index $q$ controls an overall phase factor that depends on the longitude.

With $\bpsipqone$ and $\bpsipqtwo$ representing the plane waves   $1$ and $2$, respectively, the
double-indexed overlap
\begin{equation}
\label{def-DIoverlap}
\upsilonpqonetwo= {\bpsipqone}^\dag\.{\bpsipqtwo}
\end{equation}
yields the \textit{double-indexed geometric phase} \cite{DIGP}
\begin{equation}
\label{def-DIGP}
\Psipqonetwo=\Arg\lec\upsilonpqonetwo\ric\,.
\end{equation}

\subsection{Asymmetric Poincar\'e spinor and asymmetric geometric phase}\label{sec:aGP}
Comparison of Eqs.~\eqref{def-PS-0} and \eqref{def-DIPS} shows that
\begin{equation}
\label{PS-DIPS}
\les\underline{\tpsi}^{(1,0)}\ris=\bpsis\,.
\end{equation}
The choice $(p,q)=(1,1)$ delivers the asymmetric Poincar\'e spinor \cite{Das}
\begin{equation}
\label{def-PA-0}
\bpsia=\les\underline{\tpsi}^{(1,1)}\ris= \exp\left(i\alpha/2\right)\bpsis
=\les
\begin{array}{c}
\cos\left(\frac{\pi}{4}-\frac{\beta}{2}\right)
\\[5pt]
\sin\left(\frac{\pi}{4}-\frac{\beta}{2}\right)\exp\left(i\alpha\right)
\end{array}
\ris\,.
\end{equation}
Whereas the angle $\alpha$ appears in both elements of $\bpsis$, it appears in
only one element of $\bpsia$. Therefore, $\bpsis$ has been named the \textit{symmetric Poincar\'e spinor}
and  $\bpsia$   the \textit{asymmetric Poincar\'e spinor} \cite{LakhtakiavdH}.

With $\bpsiaone$ and $\bpsiatwo$ representing the plane waves   $1$ and $2$, the
\textit{asymmetric geometric phase} is defined as \cite{Das,Lakh-ReuschGP}
\begin{equation}
\label{def-aGP}
\Psiaonetwo=\Arg\lec{\bpsiaone}^\dag\.{\bpsiatwo}\ric\,.
\end{equation}
It is related to the symmetric geometric phase through
\begin{equation}
\label{aGP-sGP}
\Psiaonetwo=\Psisonetwo+\frac{\alpha_2-\alpha_1}{2}\pmod{2\pi}\,.
\end{equation}
Thus, the asymmetric and the symmetric geometric phases differ by half the difference of the longitudes, and are not equal unless $\alpha_1=\alpha_2$. Since the asymmetric and the symmetric geometric phases are both
of the form $\tPsi^{(1,q)}_{mn}$, their values accumulated along any closed circuit on the Poincar\'e sphere are identical;
i.e., $\Psi^{\rm a}_{1231}=\Psis_{1231}$.

Both $\bpsis$ and $\bpsia$ are affected by the indeterminacy of $\alpha$ at the poles.
At the north pole ($\beta=\pi/2$), $\bpsia=\les1\ \ 0\ris^T$ irrespective of $\alpha$, but
$\bpsis=\les\exp(-i\alpha/2)\ \ 0\ris^T$ depends on $\alpha$. At the south pole ($\beta=-\pi/2$),
both $\bpsis=\les0\ \ \exp(i\alpha/2)\ris^T$ and $\bpsia=\les0\ \ \exp(i\alpha)\ris^T$ depend on $\alpha$.
Therefore, a convention is needed whenever one of the two plane waves being compared is circularly polarized. The usual practice is to associate $\alpha=0$ with circularly polarized plane waves.

The symmetric and asymmetric Poincaré spinors represent the same polarization state but differ in their choices of overall phase. Accordingly, the geometric phases obtained from their overlaps are gauge-dependent quantities for an open comparison, although the magnitudes of the overlaps and the phases accumulated along closed circuits are gauge-independent. Neither spinor retains the overall phase of the electric field phasor, which must be specified separately when the interference of actual plane waves is considered. Furthermore, the double-indexed spinor with ($p\ne1$) generally maps the original polarization state onto a different polarization state on the Poincar\'e sphere \cite{DIGP}. These distinctions notwithstanding, the geometric phases defined through prescribed spinors can serve as descriptors of changes in polarization state arising from the interaction of electromagnetic waves with materials of architected morphology.

\section{Geometric phases and nanoscale morphology}\label{sec:morph}

Two experimental studies have shown that geometric phases are sensitive to the nanoscale morphology of thin films. First,
Das \textit{et al.}\ \cite{Das} measured the transmission-mode geometric phase 
of a He--Ne laser beam ($\lambdao=632.8$~nm) 
\begin{itemize}
\item transmitted through a columnar thin film (CTF), which is an assembly of
parallel and identical nanowires inclined with respect to the substrate \cite{HWbook}, with the
same beam
\item transmitted through a structurally right-handed CSTF, which is an assembly of
identical, upright, and right-handed  nanohelixes \cite{STFbook}. 
\end{itemize}
Both thin films were made  of zinc selenide by physical vapor deposition under identical conditions,
except that the substrate was rotated during the deposition of the CSTF but not of the CTF. With the laser beam incident
within a few degrees of the thickness direction (designated as the $z$ axis), the value of the asymmetric geometric phase and its variation with the angle
of incidence were found to depend strongly on the nanocolumnar morphology. 

Second, Mandal \textit{et al.}\ \cite{Mandal}   compared two
structurally right-handed CSTFs of zinc selenide, each  12 periods thick, deposited under identical conditions except for the
time allocated for the deposition of a period. The two CSTFs therefore had
different structural periods, and the circular Bragg regime of only one of them contained the free-space wavelength
$\lambdao=632.8$~nm. The symmetric and
asymmetric transmission-mode geometric phases were found to bear distinguishable features arising from the circular Bragg phenomenon,
the asymmetric geometric phase being very nearly null for RCP incidence, as predicted by theory \cite{Lakh2024pra}, but varying between $-\pi/2$ and $\pi/2$ for LCP incidence.

Both experimental studies were restricted to a single free-space wavelength and to essentially normal incidence.
Theory indicates that much more information lies in the dependences of geometric phases on the free-space
wavelength, the direction of incidence, and the polarization state of the incident plane wave. The transmission-mode
geometric-phase spectrum of a slab of a dielectric structurally chiral material, such as a CSTF, contains a signature of the circular
Bragg phenomenon, provided that the incident plane wave is not RCP, whether the slab is structurally right-handed or
structurally left-handed \cite{Lakh2024josab}. That signature is affected by the number of structural periods
and by the structural handedness, but not in an easily predictable way \cite{Lakh2024josab}. Calculations of the
reflection-mode and transmission-mode geometric phases of CSTFs of both structural handednesses over the full ranges of the angle
of incidence and the azimuthal angle have shown that the signature of the circular Bragg phenomenon blueshifts as the incidence becomes
more oblique and, for normal incidence, undulates twice as the azimuthal angle increases from $0^\circ$ to $360^\circ$
\cite{LakhCBPupdated}.

Theory also indicates that geometric phases can discriminate between different types of defects in a CSTF.
The insertion of a central phase defect in a CSTF with a modest number of structural periods creates a spectral reflection
hole in the circular Bragg regime, for co-handed circularly polarized incidence but not for
cross-handed circularly polarized incidence  \cite{Lakh2024pra}. The phase defect can be either a
twist defect, in which one half of the CSTF is rotated about the thickness direction relative to the other half, or a
layer defect, in which a CTF is inserted between the two halves. Both types of defects yield similar transmittance
spectrums, but when the incident plane wave is cross-handed, the geometric phase of the transmitted plane wave contains evidence of both
the circular Bragg regime and the spectral reflection hole, and that evidence is indicative of the type of defect
\cite{Lakh2024pra}. Even a spectral transmission hole, which arises when the number of structural periods is large,  remains evident in the
transmission-mode geometric phase for cross-handed incidence \cite{Lakh2024pra}. But it
 may be difficult for observation in the transmittance spectrum because of absorption. 
 
 Therefore, in order to illustrate the connection between nanoscale
morphology and geometric phase, a stack of twisted CSTFs is explored in the remainder of this chapter.

\section{Stack of twisted CSTFs}\label{sec:bvp}

Suppose that there are $m\in\lec1,2,\ldots,M\ric$ identical CSTFs stacked along the $z$ axis. 
The $m^{\rm th}$ CSTF has $N_m$ full periods, occupies the region $z_{m-1}<z<z_m$, where
\begin{equation}
\label{def-zm}
z_0=0\,,\qquad z_m=z_{m-1}+2N_m\Omega\,,\quad m\in\lec1,2,\ldots,M\ric\,,
\end{equation}
where $2\Omega$ is the structural period of a CSTF \cite{STFbook}.
The stack therefore occupies the region $0<z<L$, where
$L=z_M=2\Omega(N_1+N_2+\dots+N_M)$
is the total thickness. The half-spaces $z<0$ and $z>L$ are vacuous.

The relative permittivity dyadic of the stack is given by \cite{STFbook}
\begin{align}
\nonumber
\=\eps(z,\lambdao)=\,&\Sz\les h\le\frac{\pi z}{\Omega}+\twistm{m}\ri\ris\.\Sy(\chi)\.\epsloc(\lambdao)\.\Sy^T(\chi)\.\Sz^T\les h\le\frac{\pi z}{\Omega}+\twistm{m}\ri\ris\,,
\\
&\qquad z_{m-1}<z<z_m\,,\quad m\in\lec1,2,\ldots,M\ric\,,
\label{eps-stack}
\end{align}
where
\begin{equation}
\epsloc(\lambdao)=\epsa(\lambdao)\,\uz\uz+\epsb(\lambdao)\,\ux\ux+\epsc(\lambdao)\,\uy\uy
\end{equation}
is the local relative permittivity dyadic, the rotation dyadics
\begin{equation}
\left.\begin{array}{l}
\Sz(\zeta)=\le\ux\ux+\uy\uy\ri\cos\zeta+\le\uy\ux-\ux\uy\ri\sin\zeta+\uz\uz
\\[5pt]
\Sy(\chi)=\le\ux\ux+\uz\uz\ri\cos\chi+\le\uz\ux-\ux\uz\ri\sin\chi+\uy\uy
\end{array}\right\}\,,
\end{equation}
$\chi\in(0,\pi/2]$, and $h=1$ for structural right-handedness and $h=-1$ for structural left-handedness \cite{Lakh2024pra}.
Both structural handedness and twist are captured by the argument of $\Sz$, so that the $m^{\rm th}$ CSTF is rotated about the $z$ axis by the angle $h\twistm{m}$. The CSTF is dispersive because the
relative permittivity scalars
$\epsa$, $\epsb$, and $\epsc$ depend on $\lambdao$.
As $z_{m-1}$ is an integer multiple of $2\Omega$ for all $m$, all $M$ CSTFs would be identical in every respect if
$\twistm{m}$ were the same for all $m$. A twist defect of angle $h\left(\twistm{m+1}-\twistm{m}\right)$ exists at the interface $z=z_m$ of
the $m^{\rm th}$ and the $(m+1)^{\rm th}$ CSTFs, $m\in\lec1,2,\ldots,M-1\ric$. Such a defect is created when a CSTF is
deposited on top of another CSTF that is rotated about the thickness direction relative to the first CSTF
\cite{Crossover1,Crossover2,Spacerless}. A central twist defect creates a narrowband feature in the
spectral regime of the circular Bragg phenomenon \cite{Spacerless,Crossover1,Crossover2,Sensing}.

\subsection{Incident, reflected, and transmitted plane waves}\label{sec:fields}
Suppose that a plane wave propagating in the half-space $z<0$ is incident on the stack at an angle
$\thetainc\in[0,\pi/2)$ with respect to the $+z$ axis and at an angle $\phiinc\in[0,2\pi)$ with respect to
the $x$ axis in the $xy$ plane. Following Eq.~\eqref{eqE-circ}, the electric and magnetic field phasors of the incident plane wave are given by
\begin{subequations}
\label{Einc}
\begin{align}
\Ei&=\les \fraz{\le i\sp\inc - \#p\inc \ri}{\sqrt{2}} \, \aal -\, \fraz{\le i\sp\inc +\#p\inc \ri}{\sqrt{2}} \, \aar \ris
\nonumber\\
&\qquad\times\Phi\inc(x,y)\,\exp\left(i\ko z\cos\thetainc\right)\,,
\\[5pt]
\Hi&=-i\etao^{-1}\les \fraz{\le i\sp\inc - \#p\inc \ri}{\sqrt{2}} \, \aal +\, \fraz{\le i\sp\inc +\#p\inc \ri}{\sqrt{2}} \, \aar \ris
\nonumber\\
&\qquad\times\Phi\inc(x,y)\,\exp\left(i\ko z\cos\thetainc\right)\,,
\end{align}
\end{subequations}
for $z<0$, where
 \begin{equation}
 \left.\begin{array}{l}
\sp\inc=-\ux\sin\phi\inc + \uy \cos\phi\inc \\[5pt]
\#p\inc=-\le \ux \cos\phi\inc + \uy \sin\phi\inc \ri \cos{\theta\inc}
 + \uz \sin{\theta\inc}\\[5pt]
 \Phi\inc(x,y)=\exp{\les i\ko \le x\cos\phiinc + y\sin\phiinc \ri\sin\thetainc\ris}
\end{array}
\right\}
\, .
\end{equation}
The incident plane wave is LCP if $\aal=1$ and $\aar=0$, and it is RCP if $\aal=0$ and $\aar=1$.

With
\begin{equation}
\#p\refl=\le \ux \cos\phi\inc + \uy \sin\phi\inc \ri \cos{\theta\inc}
 + \uz \sin{\theta\inc}\,,
 \end{equation}
the reflected plane wave is represented by
\begin{subequations}
\label{Eref}
\begin{align}
\Er&=-\les \fraz{\le i\sp\inc - \#p\refl \ri}{\sqrt{2}} \, \bbl -\, \fraz{\le i\sp\inc +\#p\refl \ri}{\sqrt{2}} \, \bbr \ris
\nonumber\\
&\qquad\times\Phi\inc(x,y)\,\exp\left(-i\ko z\cos\thetainc\right)\,,
\\[5pt]
\Hr&=i\etao^{-1}\les \fraz{\le i\sp\inc - \#p\refl \ri}{\sqrt{2}} \, \bbl +\, \fraz{\le i\sp\inc +\#p\refl\ri}{\sqrt{2}} \, \bbr \ris
\nonumber\\
&\qquad\times\Phi\inc(x,y)\,\exp\left(-i\ko z\cos\thetainc\right)\,,
\end{align}
\end{subequations}
for $z<0$.
The transmitted plane wave is represented by
\begin{subequations}
\label{Etr}
\begin{align}
\Et&=\les \fraz{\le i\sp\inc - \#p\inc \ri}{\sqrt{2}} \, \ccl -\, \fraz{\le i\sp\inc +\#p\inc \ri}{\sqrt{2}} \, \ccr \ris
\nonumber\\
&\qquad\times\Phi\inc(x,y)\,\exp\les i\ko (z-L)\cos\thetainc\ris\,,
\\[5pt]
\Ht&=-i\etao^{-1}\les \fraz{\le i\sp\inc - \#p\inc \ri}{\sqrt{2}} \, \ccl +\, \fraz{\le i\sp\inc +\#p\inc \ri}{\sqrt{2}} \, \ccr \ris
\nonumber\\
&\qquad\times\Phi\inc(x,y)\,\exp\les i\ko (z-L)\cos\thetainc\ris\,,
\end{align}
\end{subequations}
for $z>L$.
The  amplitudes $\bbl$, $\bbr$, $\ccl$, and $\ccr$ have to be determined
by solving a boundary-value problem.

\subsection{Solution of the boundary-value problem}\label{sec:bvp-sol}

Inside the stack, the electric and magnetic field phasors are written as
\begin{equation}
\left.\begin{array}{l}
\#E(\#r)=\#e(z)\,\Phi\inc(x,y)
\\[5pt]
\#H(\#r)=\#h(z)\,\Phi\inc(x,y)
\end{array}\right\}\,,\quad 0<z<L\,.
\end{equation}
Substitution of these expressions in the source-free frequency-domain Maxwell curl equations, followed
by the elimination of $e_z(z)=\uz\.\#e(z)$ and $h_z(z)=\uz\.\#h(z)$, yields the 4$\times$4-matrix ordinary differential equation \cite{Berreman,STFbook,TMMEO}
\begin{equation}
\label{ODE}
\frac{d}{dz}\fvec=i\matP\.\fvec\,,\quad 0<z<L\,,
\end{equation}
where the column vector
\begin{equation}
\fvec=\les\begin{array}{cccc} e_x(z) & e_y(z) & h_x(z) & h_y(z)\end{array}\ris^T
\end{equation}
contains the components of $\#e(z)$ and $\#h(z)$ that are tangential to the planes $z=$~constant, and
the 4$\times$4 matrix $\matP$ depends on $\=\eps(z)$, $\ko$, $\thetainc$, and $\phiinc$.

Let $\les\#Q(\zeta)\ris$ denote the matrix that relates $\les\underline{f}(2\Omega)\ris$ to $\les\underline{f}(0)\ris$ for a single period of a CSTF that is
not twisted and is illuminated by a plane wave whose plane of incidence makes an angle $\zeta$ with the $x$ axis. This matrix
can be calculated by any of several techniques \cite{STFbook,TMMEO,Venugopal}. Rotation of the $m^{\rm th}$ CSTF by the angle $h\twistm{m}$
about the $z$ axis is equivalent to a rotation of the plane of incidence by the angle $-h\twistm{m}$
along with a rotation of the tangential components of the field phasors by $h\twistm{m}$. Hence, as the $m^{\rm th}$ CSTF consists of $N_m$ full periods,
\begin{equation}
\label{Mm}
\les\underline{f}(z_m)\ris=\les\#M_m\ris\.\les\underline{f}(z_{m-1})\ris\,,
\end{equation}
where
\begin{equation}
\label{Mm2}
\les\#M_m\ris=\les\#B(h\twistm{m})\ris\.\les\#Q(\phiinc-h\twistm{m})\ris^{N_m}\.\les\#B(-h\twistm{m})\ris
\end{equation}
and the 4$\times$4 rotation matrix
\begin{equation}
\les\#B(\zeta)\ris=\les\begin{array}{cccc}
\cos\zeta & -\sin\zeta & 0 & 0\\
\sin\zeta & \cos\zeta & 0 & 0\\
0 & 0 & \cos\zeta & -\sin\zeta\\
0 & 0 & \sin\zeta & \cos\zeta
\end{array}\ris\,.
\end{equation}
The transfer matrix of the stack is then
\begin{equation}
\label{Mstack}
\matM=\les\#M_M\ris\.\les\#M_{M-1}\ris\.\,\cdots\,\.\les\#M_2\ris\.\les\#M_1\ris\,,
\end{equation}
so that 
\begin{equation}
\les\underline{f}(L)\ris=\matM\.\les\underline{f}(0)\ris\,.
\end{equation}

The tangential components of $\#E(\#r)$ and $\#H(\#r)$ must be continuous across the planes $z=0$ and $z=L$.
Use of Eqs.~\eqref{Einc}--\eqref{Etr} delivers
\begin{equation}
\label{f0}
\les\underline{f}(0)\ris=\matK\.\les\begin{array}{c}
i\le\aal-\aar\ri/\sqrt{2}\\
-\le\aal+\aar\ri/\sqrt{2}\\
-i\le\bbl-\bbr\ri/\sqrt{2}\\
\le\bbl+\bbr\ri/\sqrt{2}
\end{array}\ris
\end{equation}
and
\begin{equation}
\label{fL}
\les\underline{f}(L)\ris=\matK\.\les\begin{array}{c}
i\le\ccl-\ccr\ri/\sqrt{2}\\
-\le\ccl+\ccr\ri/\sqrt{2}\\
0\\
0
\end{array}\ris\,,
\end{equation}
where
\begin{equation}
\matK=\les\begin{array}{c}
\les\#K_e\ris\\[3pt]
\etao^{-1}\les\#K_h\ris
\end{array}\ris\,,
\end{equation}
with the 2$\times$4 matrixes
\begin{equation}
\left.\begin{array}{l}
\les\#K_e\ris=\les\begin{array}{cccc}
-\sin\phiinc & -\cos\phiinc\cos\thetainc & -\sin\phiinc & \cos\phiinc\cos\thetainc\\
\cos\phiinc & -\sin\phiinc\cos\thetainc & \cos\phiinc & \sin\phiinc\cos\thetainc
\end{array}\ris
\\[12pt]
\les\#K_h\ris=\les\begin{array}{cccc}
-\cos\phiinc\cos\thetainc & \sin\phiinc & \cos\phiinc\cos\thetainc & \sin\phiinc\\
-\sin\phiinc\cos\thetainc & -\cos\phiinc & \sin\phiinc\cos\thetainc & -\cos\phiinc
\end{array}\ris
\end{array}\right\}\,.
\end{equation}
Therefore,
\begin{equation}
\label{bvp-final}
\les\begin{array}{c}
i\le\ccl-\ccr\ri/\sqrt{2}\\
-\le\ccl+\ccr\ri/\sqrt{2}\\
0\\
0
\end{array}\ris
=\matK^{-1}\.\matM\.\matK\.
\les\begin{array}{c}
i\le\aal-\aar\ri/\sqrt{2}\\
-\le\aal+\aar\ri/\sqrt{2}\\
-i\le\bbl-\bbr\ri/\sqrt{2}\\
\le\bbl+\bbr\ri/\sqrt{2}
\end{array}\ris
\end{equation}
is a set of four algebraic equations that can be solved for $\bbl$, $\bbr$, $\ccl$, and $\ccr$ in terms of $\aal$ and $\aar$.

\subsection{Reflection and transmission coefficients}\label{sec:coeffs}

The solution of Eq.~\eqref{bvp-final} is conveniently expressed through the reflection and transmission
coefficients defined by
\begin{subequations}
\label{def-rt}
\begin{align}
\les\begin{array}{c}\bbl\\ \bbr\end{array}\ris&=
\les\begin{array}{cc}\rLL&\rLR\\ \rRL&\rRR\end{array}\ris\.
\les\begin{array}{c}\aal\\ \aar\end{array}\ris\,,
\\[5pt]
\les\begin{array}{c}\ccl\\ \ccr\end{array}\ris&=
\les\begin{array}{cc}\tLL&\tLR\\ \tRL&\tRR\end{array}\ris\.
\les\begin{array}{c}\aal\\ \aar\end{array}\ris\,.
\end{align}
\end{subequations}
Co-polarized coefficients have both subscripts identical, whereas cross-polarized coefficients
have two different subscripts.  The right subscript identifies the polarization state of the incident
plane wave, and the left subscript of the reflected/transmitted plane wave.

The square of the magnitude of a reflection or transmission coefficient
is the corresponding reflectance or transmittance; i.e., $\RLL=\vert\rLL\vert^2$, $\TLR=\vert\tLR\vert^2$, etc. 
The total reflectances and total transmittances
\begin{equation}
\label{def-RTA}
\left.\begin{array}{l}
\RL=\RLL+\RRL\,,\quad \TL=\TLL+\TRL\, 
\\[5pt]
\RR=\RLR+\RRR\,,\quad \TR=\TLR+\TRR\, 
\end{array}\right\}
\end{equation}
for LCP and RCP incidence can then be calculated.

\subsection{Geometric phases and geodesic angles}\label{sec:GPdefs}

\subsubsection{Locations on the Poincar\'e sphere}
The Stokes parameters $\sinczero$, $\sincone$, $\sinctwo$, and $\sincthree$ of the incident plane wave
are obtained from Eq.~\eqref{Stokes} by replacing $\aal^\pm$ and $\aar^\pm$ by $\aal$ and $\aar$, respectively. Likewise, the Stokes parameters
$\srefzero$, $\srefone$, $\sreftwo$, and $\srefthree$ of the reflected plane wave are obtained by replacing
$\aal^\pm$ and $\aar^\pm$ by $\bbl$ and $\bbr$, respectively; the Stokes parameters
$\strazero$, $\straone$, $\stratwo$, and $\strathree$ of the transmitted plane wave by replacing
$\aal^\pm$ and $\aar^\pm$ by $\ccl$ and $\ccr$. Then Eqs.~\eqref{def-alphabeta} provide the
longitudes $\alphainc$, $\alpharef$, and $\alphatra$ and the latitudes $\betainc$, $\betaref$, and $\betatra$
of the incident, reflected, and transmitted plane waves, respectively, on the Poincar\'e sphere.

For LCP incidence ($\aal=1$, $\aar=0$), Eq.~\eqref{def-rt} yields $\bbl=\rLL$, $\bbr=\rRL$, $\ccl=\tLL$, and $\ccr=\tRL$, so that
\begin{equation}
\label{Stokes-L}
\left.\begin{array}{ll}
\srefzero=\RL\,,\quad &\srefone=2\,\Re\le\rLL\,\rRL^\ast\ri\,,
\\[5pt]
\sreftwo=2\,\Im\le\rLL\,\rRL^\ast\ri\,,\quad &\srefthree=\RRL-\RLL
\\[5pt]
\strazero=\TL\,,\quad &\straone=2\,\Re\le\tLL\,\tRL^\ast\ri\,,
\\[5pt]
\stratwo=2\,\Im\le\tLL\,\tRL^\ast\ri\,,\quad &\strathree=\TRL-\TLL
\end{array}\right\}\,.
\end{equation}
For RCP incidence ($\aal=0$, $\aar=1$), $\bbl=\rLR$, $\bbr=\rRR$, $\ccl=\tLR$, and $\ccr=\tRR$, so that
\begin{equation}
\label{Stokes-R}
\left.\begin{array}{ll}
\srefzero=\RR\,,\quad &\srefone=2\,\Re\le\rLR\,\rRR^\ast\ri\,,
\\[5pt]
\sreftwo=2\,\Im\le\rLR\,\rRR^\ast\ri\,,\quad &\srefthree=\RRR-\RLR
\\[5pt]
\strazero=\TR\,,\quad &\straone=2\,\Re\le\tLR\,\tRR^\ast\ri\,,
\\[5pt]
\stratwo=2\,\Im\le\tLR\,\tRR^\ast\ri\,,\quad &\strathree=\TRR-\TLR
\end{array}\right\}\,.
\end{equation}
The incident plane wave is located at the south pole ($\betainc=-\pi/2$) of the Poincar\'e sphere for LCP
incidence and at the north pole ($\betainc=\pi/2$) for RCP incidence. The longitude $\alphainc=0$ because the incident plane wave is circularly polarized.

\subsubsection{Transmission-mode geometric phases}
Let $\bpsisinc$ and $\bpsiainc$ denote the symmetric and the asymmetric Poincar\'e spinors of the incident plane wave,
obtained from Eqs.~\eqref{def-PS-0} and \eqref{def-PA-0}, respectively, using $\lec\alphainc,\betainc\ric$. Likewise, let
$\bpsistra$ and $\bpsiatra$ denote the symmetric and the asymmetric Poincar\'e spinors of the transmitted plane wave,
obtained using $\lec\alphatra,\betatra\ric$. With the incident plane wave as the reference, the symmetric and the asymmetric transmission-mode overlaps are
\begin{equation}
\label{def-nutau}
\upsilontaus=\bpsisinc^\dag\.\bpsistra
\quad{\rm and}\quad
\upsilontaua=\bpsiainc^\dag\.\bpsiatra\,,
\end{equation}
respectively, and the symmetric and the asymmetric transmission-mode geometric phases are
\begin{equation}
\label{def-tau}
\taus=\Arg\le\upsilontaus\ri
\quad{\rm and}\quad
\taua=\Arg\le\upsilontaua\ri\,,
\end{equation}
respectively.  
The corresponding geodesic angle is
\begin{equation}
\label{def-Dtr}
\Dtr=\cos^{-1}\left[\sin\beta\inc\sin\beta\tr+\cos\beta\inc\cos\beta\tr\cos\left(\alpha\inc-\alpha\tr\right)\right]\,.
\end{equation}
Since the symmetric and the asymmetric Poincar\'e spinors differ only by the factor $\exp(-i\alpha/2)$, the
two transmission-mode geometric phases are related by
\begin{equation}
\label{tau-a-s}
\taua-\taus=\frac{1}{2}\le\alphatra-\alphainc\ri\pmod{2\pi}\,,
\end{equation}
in accordance with Eq.~\eqref{aGP-sGP}. They are therefore different from each other unless $\alphatra=\alphainc$.

A subscript L or R on $\taus$, $\taua$, and $\Dtr$ indicates that the incident plane wave is LCP or RCP, respectively; $\alphatra$ and $\betatra$ are then computed from Eq.~\eqref{Stokes-L} or Eq.~\eqref{Stokes-R}, respectively.
With $\alphainc=0$ and $\betainc=\mp\pi/2$, Eqs.~\eqref{def-PS-0} and \eqref{def-PA-0} yield
\begin{equation}
\les\underline{\psi}^{\rm s}_{\rm inc}\ris_{\rm L}=\les\underline{\psi}^{\rm a}_{\rm inc}\ris_{\rm L}=\les\begin{array}{c}0\\1\end{array}\ris\,
\quad{\rm and}\quad
\les\underline{\psi}^{\rm s}_{\rm inc}\ris_{\rm R}=\les\underline{\psi}^{\rm a}_{\rm inc}\ris_{\rm R}=\les\begin{array}{c}1\\0\end{array}\ris\,,
\end{equation}
so that Eqs.~\eqref{def-tau}--\eqref{tau-a-s} lead to
\begin{equation}
\label{tau-LR}
\left.\begin{array}{lll}
\taus_{\rm L}=\fraz{\alphatra}{2}\,,&\quad \taua_{\rm L}= \alphatra \,,&\quad \Dtr_{\rm L}=\fraz{\pi}{2}+\betatra
\\[10pt]
\taus_{\rm R}=-\fraz{\alphatra}{2}\,,&\quad \taua_{\rm R}=0\,,&\quad \Dtr_{\rm R}=\fraz{\pi}{2}-\betatra
\end{array}\right\}\,,
\end{equation}
provided that $\betatra\ne\pi/2$ for LCP incidence and $\betatra\ne-\pi/2$ for RCP incidence.
The identity $\taua_{\rm R}\equiv0$ \cite{Lakh2024pra} is a consequence of the independence of $\bpsia$ from $\alpha$ at the north pole, whereas $\taus_{\rm R}$ is generally nonzero.
The transmission-mode geometric phases are undefined when the transmitted plane wave is located at the pole antipodal to the incident plane wave (i.e., when $\Dtr=\pi$), and they are very sensitive to small changes in the transmitted plane wave when $\Dtr$ is close to $\pi$.

\subsubsection{Reflection-mode geometric phases}

Similarly, let $\bpsisref$ and $\bpsiaref$ denote the symmetric and the asymmetric Poincar\'e spinors of the reflected plane wave,
obtained using $\lec\alpharef,\betaref\ric$. The symmetric and the asymmetric reflection-mode overlaps
\begin{equation}
\label{def-nurho}
\upsilonrhos=\bpsisinc^\dag\.\bpsisref
\quad{\rm and}\quad
\upsilonrhoa=\bpsiainc^\dag\.\bpsiaref
\end{equation}
deliver the symmetric and the asymmetric reflection-mode geometric phases
\begin{equation}
\label{def-rho}
\rhos=\Arg\le\upsilonrhos\ri
\quad{\rm and}\quad
\rhoa=\Arg\le\upsilonrhoa\ri\,,
\end{equation}
respectively, and the corresponding geodesic angle is
\begin{equation}
\label{def-Dref}
\Dref=\cos^{-1}\left[\sin\beta\inc\sin\beta\refl+\cos\beta\inc\cos\beta\refl\cos\left(\alpha\inc-\alpha\refl\right)\right]\,.
\end{equation}
The two reflection-mode geometric phases are related by
\begin{equation}
\label{rho-a-s}
\rhoa-\rhos=\frac{1}{2}\le\alpharef-\alphainc\ri\pmod{2\pi}\,.
\end{equation}
With the subscript L or R appended to indicate LCP or RCP incidence, respectively, and $\alpharef$ and $\betaref$ computed from Eq.~\eqref{Stokes-L} or Eq.~\eqref{Stokes-R}, respectively,
\begin{equation}
\label{rho-LR}
\left.\begin{array}{lll}
\rhos_{\rm L}=\fraz{\alpharef}{2}\,,&\quad \rhoa_{\rm L}= \alpharef\,,&\quad \Dref_{\rm L}=\fraz{\pi}{2}+\betaref
\\[10pt]
\rhos_{\rm R}=-\fraz{\alpharef}{2}\,,&\quad \rhoa_{\rm R}=0\,,&\quad \Dref_{\rm R}=\fraz{\pi}{2}-\betaref
\end{array}\right\}\,,
\end{equation}
provided that $\betaref\ne\pi/2$ for LCP incidence and $\betaref\ne-\pi/2$ for RCP incidence.
The reflection-mode geometric phases are undefined when $\Dref=\pi$, and they are very sensitive to small changes in the reflected plane wave when $\Dref$ is close to $\pi$.

\section{Numerical results}\label{sec:nr}

The boundary-value problem formulated in Sec.~\ref{sec:bvp} was solved numerically for stacks of identical
structurally right-handed ($h=1$) CSTFs. To incorporate dispersion and dissipation in a causal manner, the relative
permittivity scalars of the CSTF were modeled by the single-resonance Lorentzian functions \cite{Lakh2024pra}
\begin{equation}
\eps_{\rm a,b,c}(\lambdao) = 1+\dfrac{p_{\rm a,b,c}}
{1+\left({\dfrac{{1}}{N_{\rm a,b,c}}-\dfrac{{i\lambda_{\rm a,b,c}}}{\lambdao}}\right)^2}\,.
 \label{Lorentz}
 \end{equation}
where the values of $p_{\rm a,b,c}$ determine the oscillator strengths, the resonance wavelengths are
$\lambda_{\rm a,b,c}/\sqrt{1+N_{\rm a,b,c}^{-2}}$, and the resonance linewidths are $\lambda_{\rm a,b,c}/N_{\rm a,b,c}$. The Lorentzian parameters were fixed as $p_{\rm a}=2.3$, $p_{\rm b}=3.0$, $p_{\rm c}=2.2$,
$\lambda_{\rm a}=\lambda_{\rm c}=260$~nm, $\lambda_{\rm b}=270$~nm, and $N_{\rm a}=N_{\rm b}=N_{\rm c}=130$, as in Ref.~\citenum{Lakh2024pra}.
Furthermore, $\chi=37^\circ$ and $\Omega=150$~nm were fixed. Every stack examined contained a total of
$\sum_{m=1}^{M}N_m=10$ periods, so that its thickness $L=3$~\SImu m was the same in all calculations.
The plane of incidence was fixed by setting $\phi\inc=0^\circ$, and calculations were made for
$\lambdao\in[400,800]$~nm and $\thetainc\in[0^\circ,90^\circ)$.

Figures~\ref{Fig2a}--\ref{Fig5} are organized identically. The first two rows present the reflectance, the reflection-mode geodesic angle,
and the symmetric and asymmetric reflection-mode geometric phases for RCP and LCP incidence, respectively; the last two rows present
the corresponding transmission-mode quantities. The geodesic angles are normalized by $\pi$, and the geometric phases are
normalized by $2\pi$ after being mapped onto $[0,2\pi)$, so that all quantities in every figure lie between $0$ and $1$.

\subsection{Variable twist defect at the center}\label{sec:nr-center}

Figure~\ref{Fig2a} pertains to a stack of two CSTFs with $N_1=N_2=5$ and $\twistm{1}=\twistm{2}=0^\circ$.
This stack is a defect-free CSTF with $10$ periods, and it serves as the reference.
The circular Bragg phenomenon is evident as a high-reflectance band in the plot of $\RR$.
A corresponding low-transmittance trough appears in the plot of $\TR$.
For normal incidence, both features are centered at $\lambdao\approx600$~nm.
Both features blueshift as $\thetainc$ increases \cite{Lakh2024pra}.
No such feature is present in the plots of $\RL$ and $\TL$, because the CSTF is structurally right-handed.
Fabry--P\'erot fringes are present on both sides of the circular Bragg regime.
These fringes arise from the finite thickness of the stack.

As required by Eqs.~\eqref{tau-LR}$_2$ and \eqref{rho-LR}$_2$, $\taua_{\rm R}\equiv0$ and $\rhoa_{\rm R}\equiv0$.
For RCP incidence, therefore, the information beyond the remittances resides in the geodesic angles and the symmetric geometric phases.
In the circular Bragg regime, $\Dref_{\rm R}$ is small.
Hence, the reflected plane wave is nearly RCP.
In contrast, $\Dtr_{\rm R}$ approaches $\pi$ along a narrow ridge in the circular Bragg regime.
Hence, the transmitted plane wave there is nearly LCP, i.e., nearly orthogonal to the incident plane wave.
Accordingly, $\taus_{\rm R}$ changes abruptly across the circular Bragg regime.

For LCP incidence, $\Dref_{\rm L}$ is close to $\pi$ for small $\thetainc$.
The reason is that the weak reflection of an LCP plane wave is dominated by the reversal of handedness at the front face.
Consequently, $\rhos_{\rm L}$ and $\rhoa_{\rm L}$ vary erratically for $\thetainc\lesssim15^\circ$.
The plot of $\TL$ shows no evidence of the circular Bragg phenomenon.
The plot of $\Dtr_{\rm L}$ shows only a modest step across the circular Bragg regime.
In contrast, the circular Bragg phenomenon is clearly evident in the plots of $\taus_{\rm L}$ and $\taua_{\rm L}$.
Both geometric phases vary smoothly on the short-wavelength side of the circular Bragg regime.
Both display fringes on its long-wavelength side.
This finding accords with earlier ones \cite{Lakh2024josab,LakhCBPupdated}.

Figures~\ref{Fig2b}--\ref{Fig2e} show the effects of a central twist defect with $\twistm{1}=0^\circ$.
The twist angle of the second CSTF is $\twistm{2}=45^\circ$, $90^\circ$, $135^\circ$, and $180^\circ$, respectively.
For $\twistm{2}=90^\circ$, a narrow high-transmittance feature appears in the middle of the trough in the plot of $\TR$.
This feature is a spectral reflection hole, and it splits the high-reflectance band in the plot of $\RR$ \cite{Crossover2,Lakh2024pra}.
For $\twistm{2}=45^\circ$, the analogous feature lies near the long-wavelength edge of the circular Bragg regime \cite{Crossover1}.
For $\twistm{2}=135^\circ$, it lies near the short-wavelength edge.
The ridge of $\Dtr_{\rm R}\approx\pi$ in Fig.~\ref{Fig2a} is replaced by weaker ridges.
These ridges are split in two for $\twistm{2}=90^\circ$.
The region of large $\Dref_{\rm R}$ on the short-wavelength side of the circular Bragg regime is broken up into fringes.

The twist defect hardly affects $\RL$, $\TL$, and $\Dtr_{\rm L}$.
However, it does affect $\taus_{\rm L}$ and $\taua_{\rm L}$.
In Figs.~\ref{Fig2b} and \ref{Fig2c}, fringes break up the smooth region on the short-wavelength side of the circular Bragg regime.
For $\twistm{2}=135^\circ$ (Fig.~\ref{Fig2d}), that smooth region largely survives.
Instead, the fringes on the long-wavelength side are rearranged.
Thus, the transmission-mode geometric phases for LCP incidence reveal a twist defect that the LCP remittances do not.

Figure~\ref{Fig2e} is hardly distinguishable from Fig.~\ref{Fig2a}.
Appendix~\ref{app:180} shows that a $180^\circ$-twist defect has no effect for normal incidence.
For oblique incidence, its effect is weak for the parameters chosen here.
Indeed, Figs.~\ref{Fig2e} and \ref{Fig2a} differ only in the geometric phases at oblique incidence.
Appendix~\ref{app:180} also shows that, for normal incidence, a twist defect of angle $\twistm{2}$ is equivalent to one of angle $\twistm{2}-180^\circ$.
Thus, a $135^\circ$ twist acts as a $-45^\circ$ twist, i.e., as a $45^\circ$ twist of the opposite sense.
That is why the spectral reflection holes for $\twistm{2}=45^\circ$ and $135^\circ$ lie on opposite sides of the center of the circular Bragg regime.

\subsection{Variable location of the twist defect}\label{sec:nr-location}

Figures~\ref{Fig3a}--\ref{Fig3e} show the effects of moving a $90^\circ$-twist defect through the stack, with $N_1+N_2=10$.
The case $N_1=N_2=5$ is shown in Fig.~\ref{Fig2c}.
The spectral reflection hole in the plot of $\TR$ is clearly visible for $\{N_1,N_2\}=\{4,6\}$, $\{5,5\}$, and $\{6,4\}$.
It is hardly discernible when the twist defect lies only two periods away from either face of the stack.

Next, compare Fig.~\ref{Fig3a} with Fig.~\ref{Fig3e}, and Fig.~\ref{Fig3b} with Fig.~\ref{Fig3d}.
The plots of $\TR$ and $\TL$ are nearly unaltered when $N_1$ and $N_2$ are interchanged.
The spectral reflection hole remains at $\lambdao\approx600$~nm for normal incidence.
The plot of $\Dtr_{\rm R}$ changes only modestly.
In contrast, the reflection-mode quantities depend on which CSTF faces the incident plane wave.
When $N_1=8$, the plot of $\RR$ resembles that of a defect-free CSTF.
The reason is that the front CSTF is thick enough to reflect most of the incident RCP plane wave before it reaches the twist defect.
When $N_1=2$, the high-reflectance band is weaker and modified.
The transmission-mode geometric phases $\taus_{\rm R}$, $\taus_{\rm L}$, and $\taua_{\rm L}$ also differ visibly when $N_1$ and $N_2$ are interchanged.
The transmittances do not.
Thus, the geometric phases carry information on the location of a twist defect that is not evident in the transmittances.

\subsection{Multiple twist defects}\label{sec:nr-multiple}

Figure~\ref{Fig4} pertains to a stack of $M=5$ CSTFs, each with $N_m=2$.
The twist angles increase in steps of $45^\circ$ from $\twistm{1}=0^\circ$ to $\twistm{5}=180^\circ$.
All four twist defects have the same sense as the structural handedness.
Hence, the stack rotates by $4\times45^\circ=180^\circ$ more than a defect-free CSTF of the same thickness.
The stack therefore behaves largely as a defect-free CSTF with a somewhat shorter effective period.
The plots of $\RR$, $\TR$, and $\Dtr_{\rm R}$ closely resemble those in Fig.~\ref{Fig2a}, and no spectral reflection hole is evident.
However, the circular Bragg regime is blueshifted from $\lambdao\approx600$~nm to $\lambdao\approx575$~nm for normal incidence.
This blueshift agrees with the reduction of the effective period by the factor $10/10.5$.
The plots of $\taus_{\rm L}$ and $\taua_{\rm L}$ exhibit fringes for $\lambdao\lesssim500$~nm.
In that spectral regime, both geometric phases vary smoothly in Fig.~\ref{Fig2a}.
Thus, the geometric phases distinguish a stack with distributed twist defects from a defect-free CSTF of a different period.
The remittances may not.

Figure~\ref{Fig5} pertains to a stack of $M=3$ CSTFs with $N_1=3$, $N_2=4$, and $N_3=3$.
The twist angles are $\twistm{1}=\twistm{3}=0^\circ$ and $\twistm{2}=90^\circ$.
This stack therefore contains two $90^\circ$-twist defects of opposite senses.
Each defect lies three periods away from the nearer face.
A broad high-transmittance feature splits the trough in the plot of $\TR$ in two.
For normal incidence, this feature is centered at $\lambdao\approx600$~nm and is about $30$~nm wide.
It is much broader than the narrow spectral reflection hole of Fig.~\ref{Fig2c}.
Correspondingly, the high-reflectance band in the plot of $\RR$ is split in two.
The ridge in the plot of $\Dtr_{\rm R}$ is split in two, as in Fig.~\ref{Fig2c}.
However, the two ridges are separated by a wider gap.
The transmission-mode geometric phases for LCP incidence again display fringes on the short-wavelength side of the circular Bragg regime.
In that spectral regime, they vary smoothly in Fig.~\ref{Fig2a}.

\subsection{General conclusions}\label{sec:nr-overall}

\begin{figure}[!ht]
\begin{center}
\includegraphics[width=\linewidth,height=0.82\textheight,keepaspectratio]{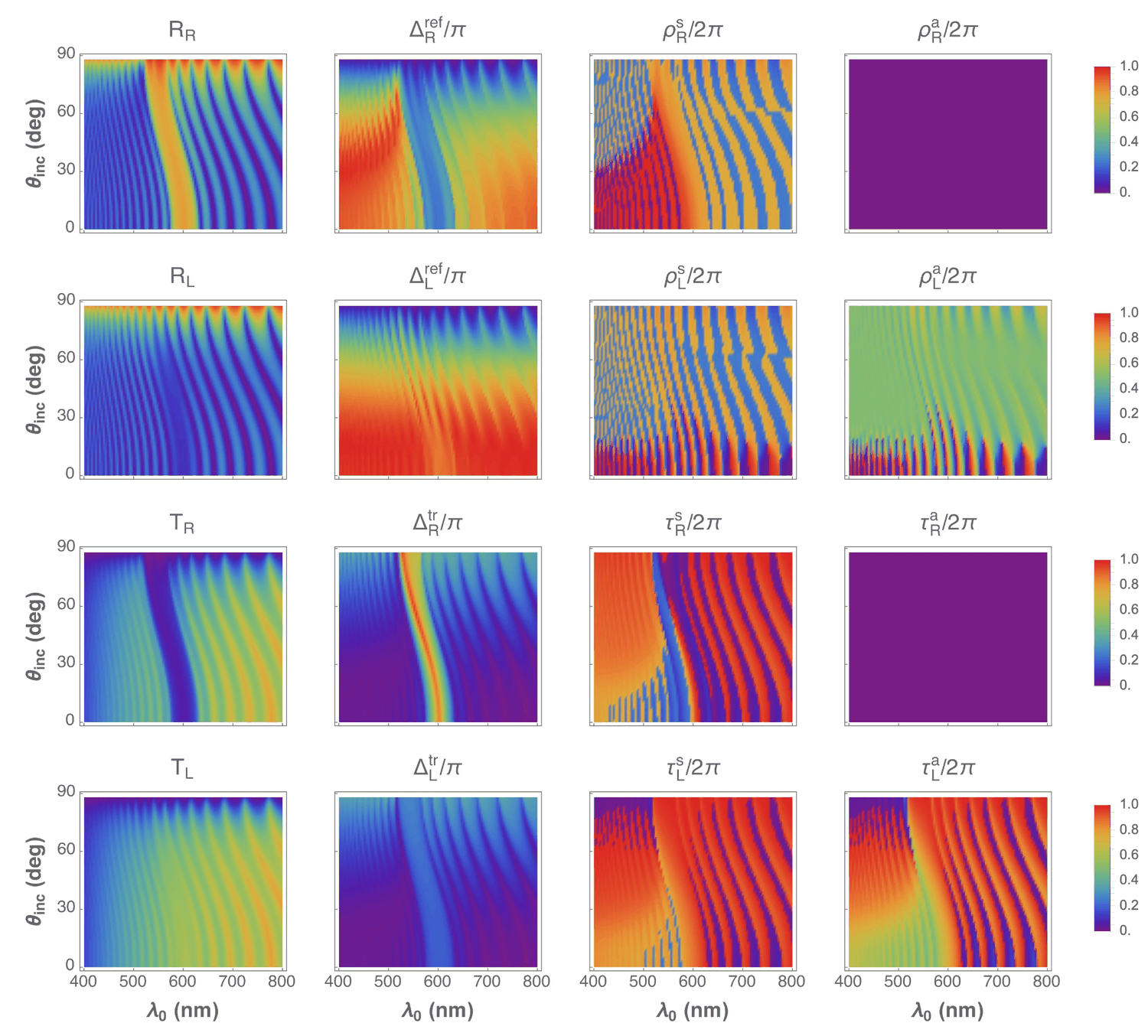}
\end{center}
\caption{Calculated values of 
(1st row) $\RR$, $\Dref_{\rm R}$, $\rho^{\rm s}_{\rm R}$, and $\rho^{\rm a}_{\rm R}$;
(2nd row) $\RL$, $\Dref_{\rm L}$, $\rho^{\rm s}_{\rm L}$, and $\rho^{\rm a}_{\rm L}$;
(3rd row) $\TR$, $\Dtr_{\rm R}$, $\tau^{\rm s}_{\rm R}$, and $\tau^{\rm a}_{\rm R}$; and
(4th row) $\TL$, $\Dtr_{\rm L}$, $\tau^{\rm s}_{\rm L}$, and $\tau^{\rm a}_{\rm L}$
as functions of $\lambdao$ and $\theta\inc$ when $\phi\inc=0^\circ$,
for a stack of $M=2$ CSTFs with
$N_1=N_2=5$ and $\twistm{1}=\twistm{2}=0^\circ$.  
}
\label{Fig2a}
\end{figure}

\begin{figure}[!ht]
\begin{center}
\includegraphics[width=\linewidth,height=0.82\textheight,keepaspectratio]{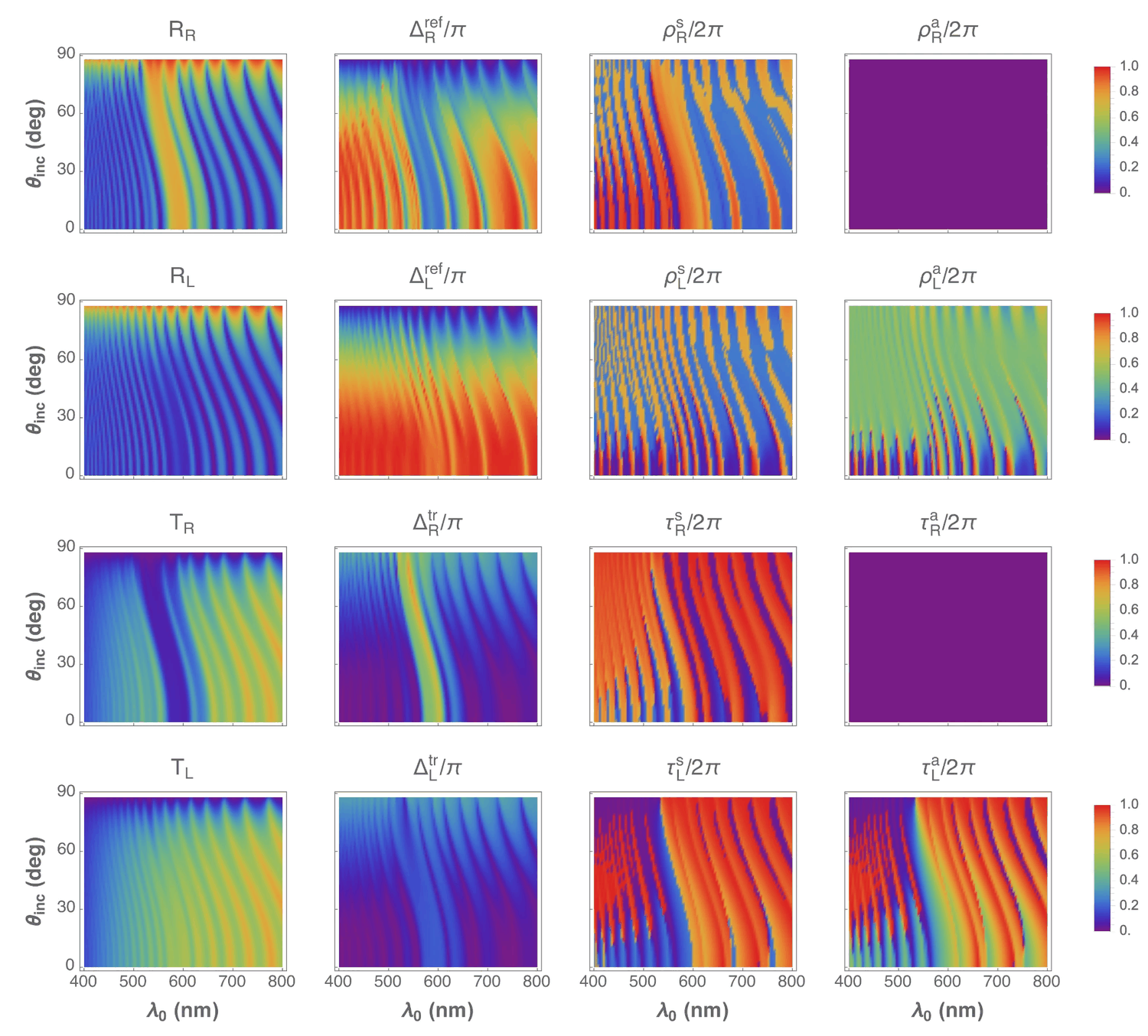}
\end{center}
\caption{Same as Fig.~\ref{Fig2a} except that $\twistm{1}=0^\circ$ and $\twistm{2}=45^\circ$.
}
\label{Fig2b}
\end{figure}

\begin{figure}[!ht]
\begin{center}
\includegraphics[width=\linewidth,height=0.82\textheight,keepaspectratio]{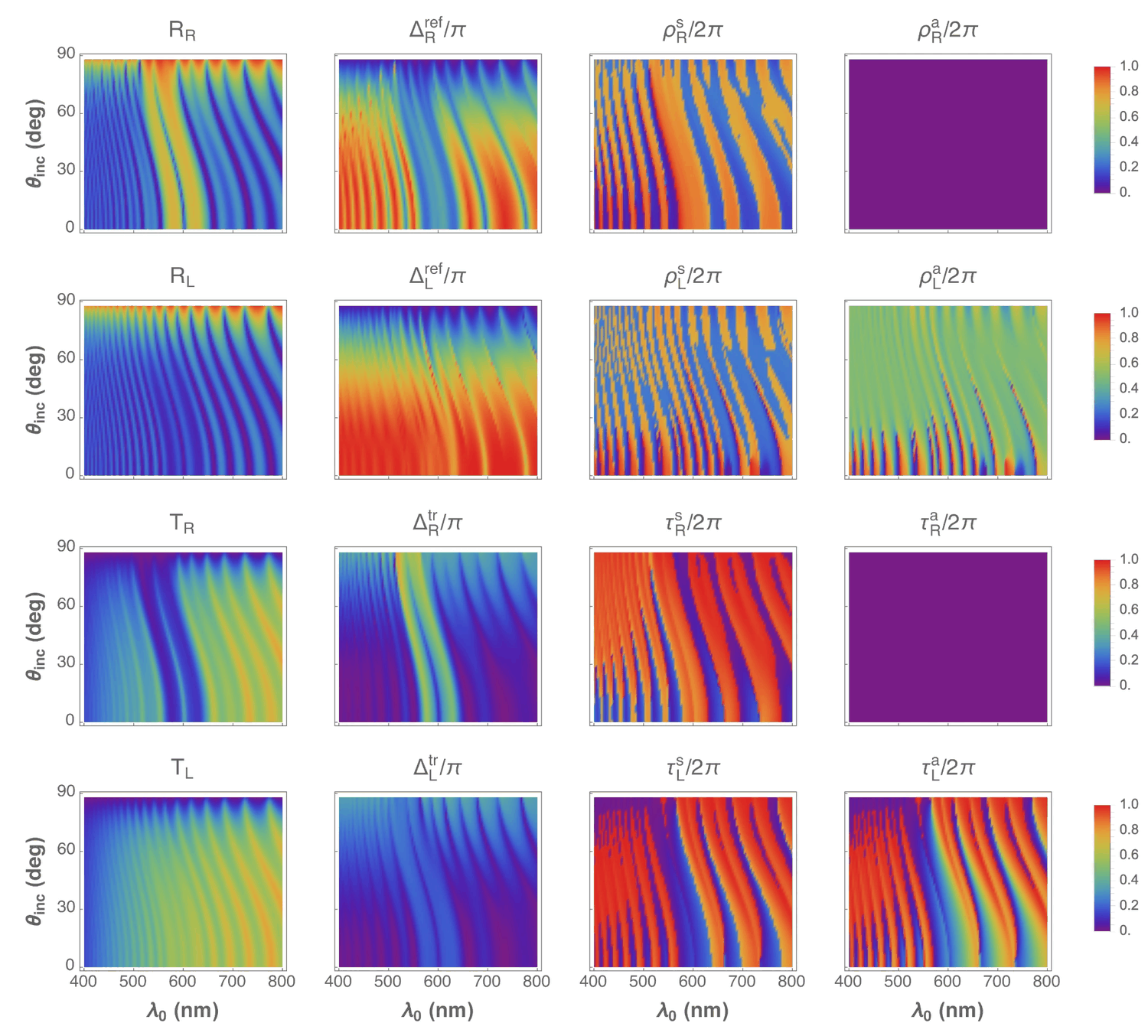}
\end{center}
\caption{Same as Fig.~\ref{Fig2a} except that $\twistm{1}=0^\circ$ and $\twistm{2}=90^\circ$.
}
\label{Fig2c}
\end{figure}

\begin{figure}[!ht]
\begin{center}
\includegraphics[width=\linewidth,height=0.82\textheight,keepaspectratio]{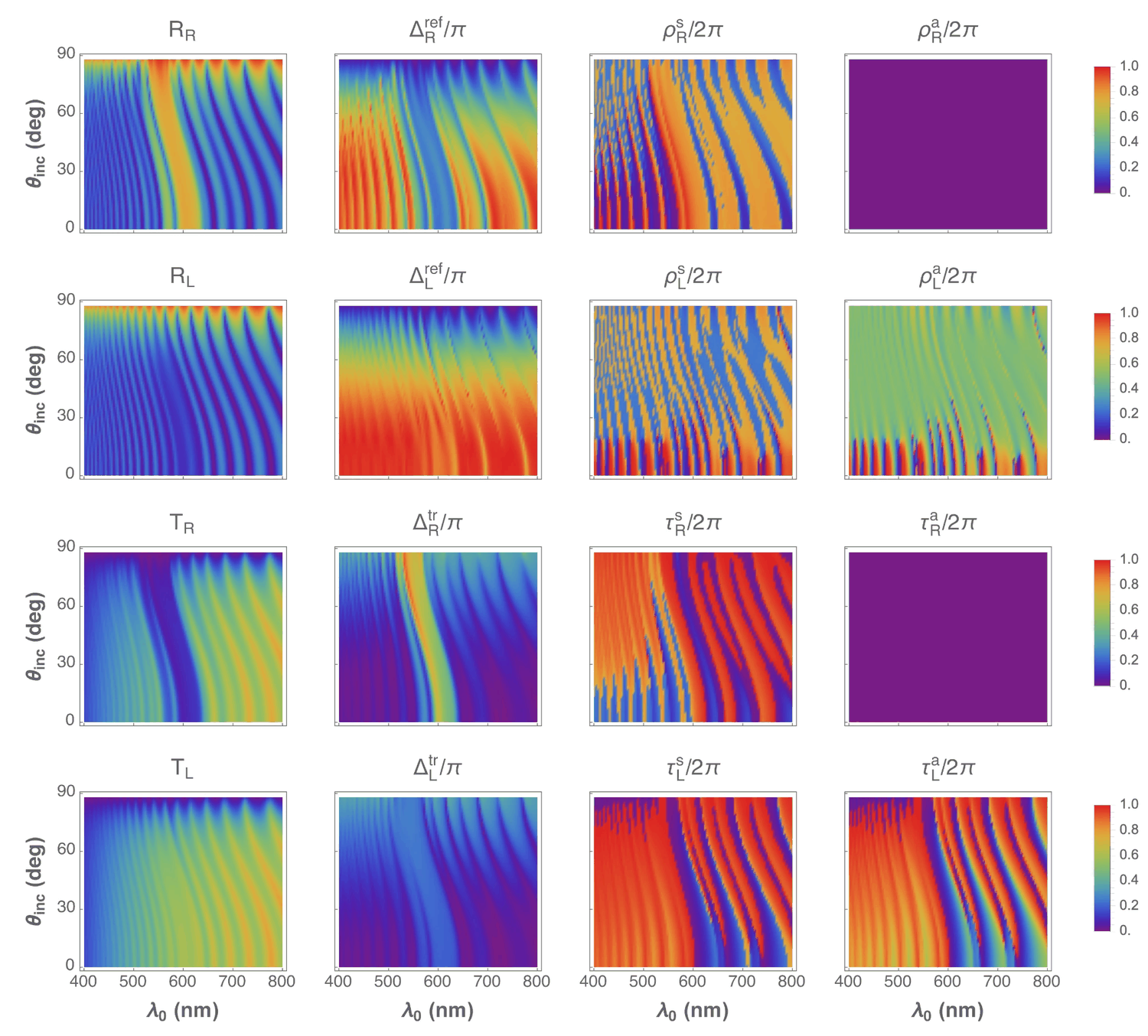}
\end{center}
\caption{Same as Fig.~\ref{Fig2a} except that $\twistm{1}=0^\circ$ and $\twistm{2}=135^\circ$.
}
\label{Fig2d}
\end{figure}

\begin{figure}[!ht]
\begin{center}
\includegraphics[width=\linewidth,height=0.82\textheight,keepaspectratio]{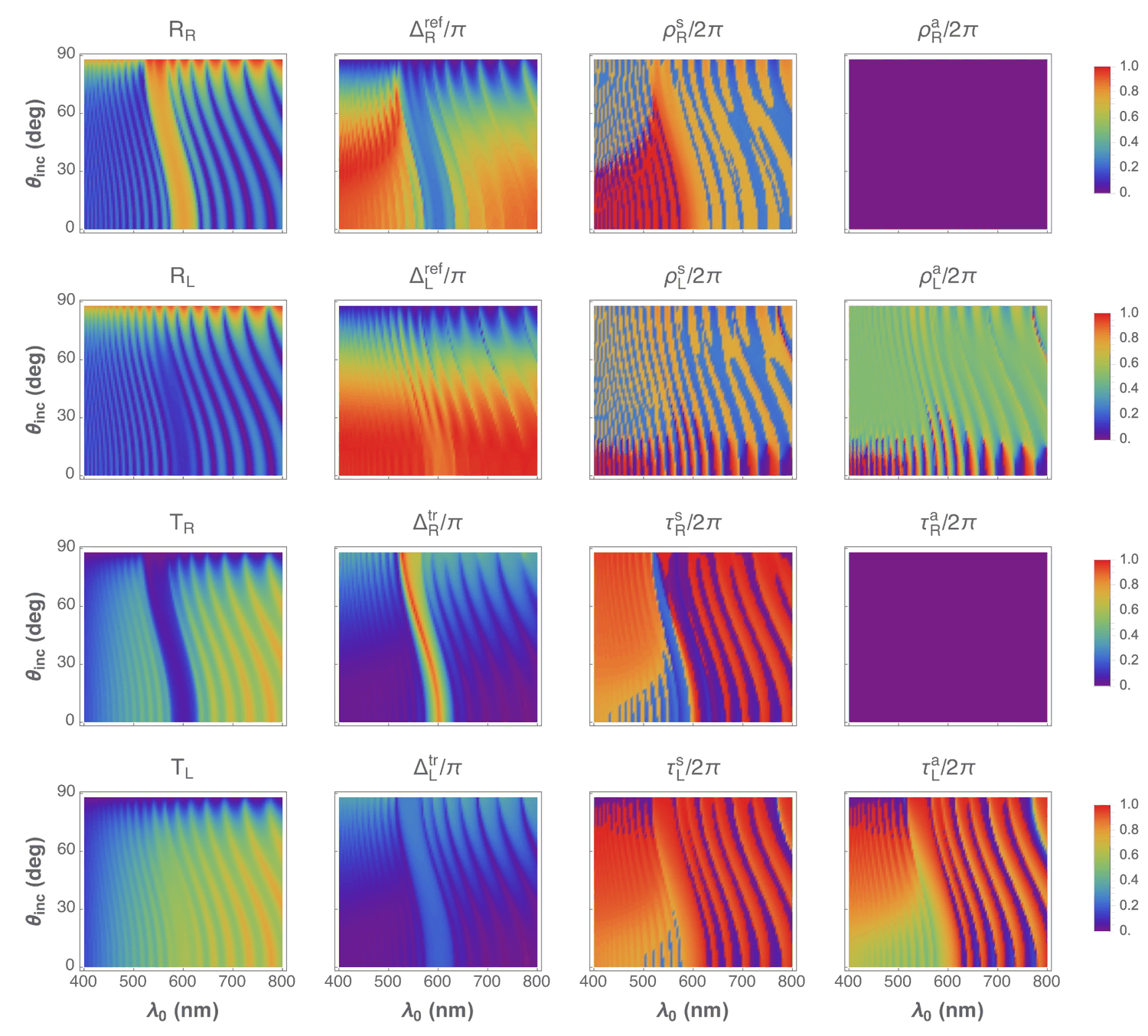}
\end{center}
\caption{Same as Fig.~\ref{Fig2a} except that $\twistm{1}=0^\circ$ and $\twistm{2}=180^\circ$.
}
\label{Fig2e}
\end{figure}

\begin{figure}[!ht]
\begin{center}
\includegraphics[width=\linewidth,height=0.82\textheight,keepaspectratio]{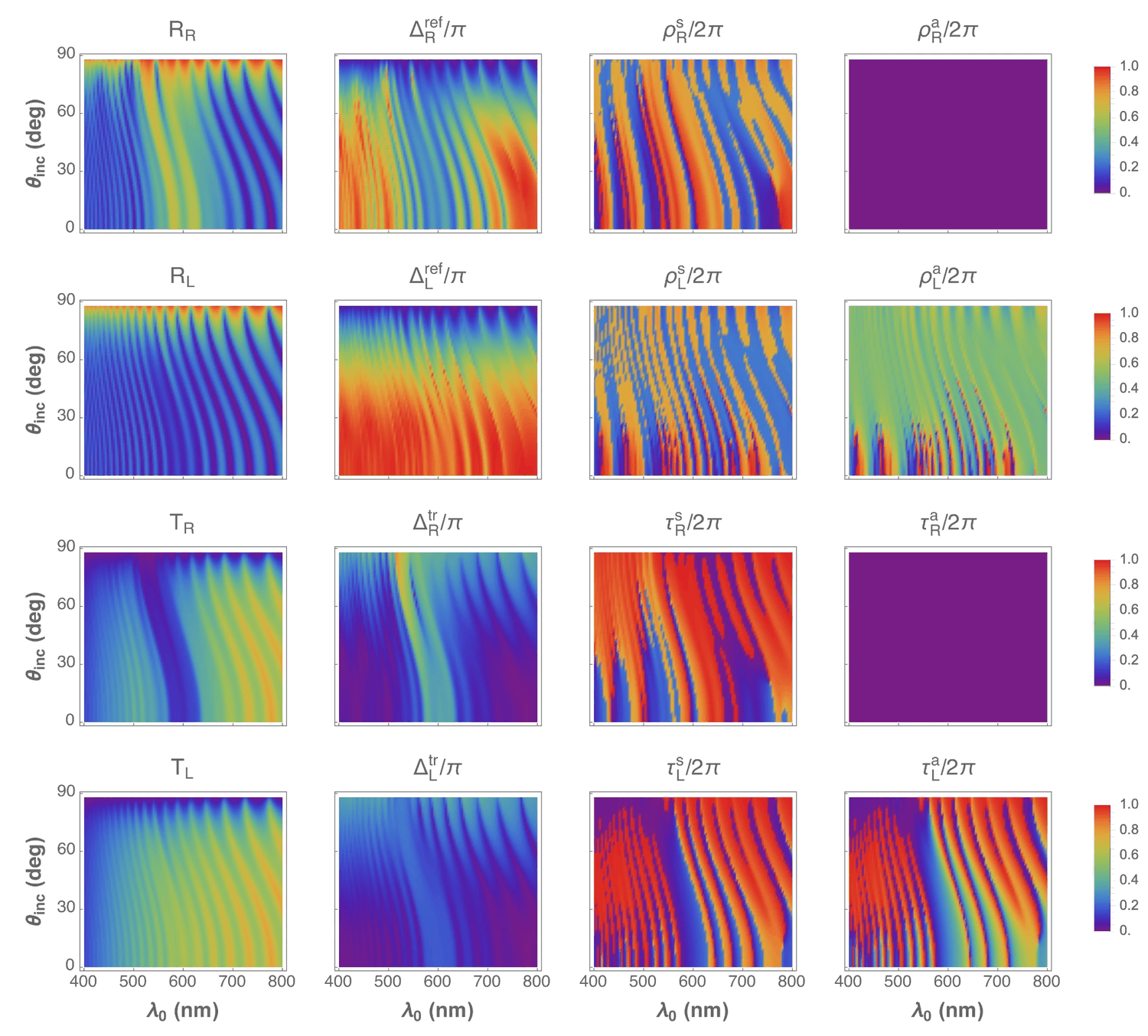}
\end{center}
\caption{Calculated values of 
(1st row) $\RR$, $\Dref_{\rm R}$, $\rho^{\rm s}_{\rm R}$, and $\rho^{\rm a}_{\rm R}$;
(2nd row) $\RL$, $\Dref_{\rm L}$, $\rho^{\rm s}_{\rm L}$, and $\rho^{\rm a}_{\rm L}$;
(3rd row) $\TR$, $\Dtr_{\rm R}$, $\tau^{\rm s}_{\rm R}$, and $\tau^{\rm a}_{\rm R}$; and
(4th row) $\TL$, $\Dtr_{\rm L}$, $\tau^{\rm s}_{\rm L}$, and $\tau^{\rm a}_{\rm L}$
as functions of $\lambdao$ and $\theta\inc$ when $\phi\inc=0^\circ$,
for a stack of $M=2$ CSTFs with
$N_1=2$, $N_2=8$, $\twistm{1}=0^\circ$, and $\twistm{2}=90^\circ$.  
}
\label{Fig3a}
\end{figure}

\begin{figure}[!ht]
\begin{center}
\includegraphics[width=\linewidth,height=0.82\textheight,keepaspectratio]{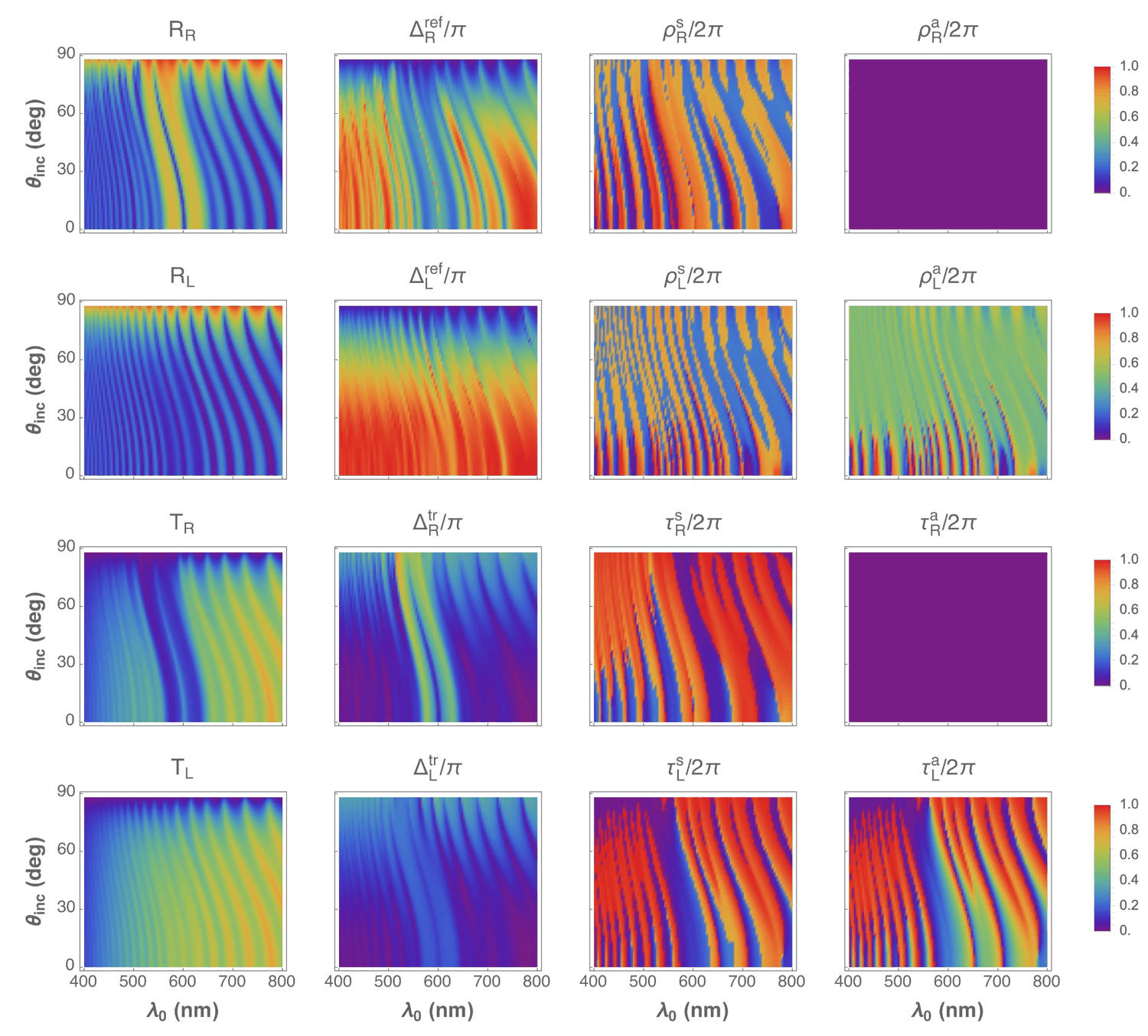}
\end{center}
\caption{Same as Fig.~\ref{Fig3a} except that $N_1=4$ and $N_2=6$.
}
\label{Fig3b}
\end{figure}

\begin{figure}[!ht]
\begin{center}
\includegraphics[width=\linewidth,height=0.82\textheight,keepaspectratio]{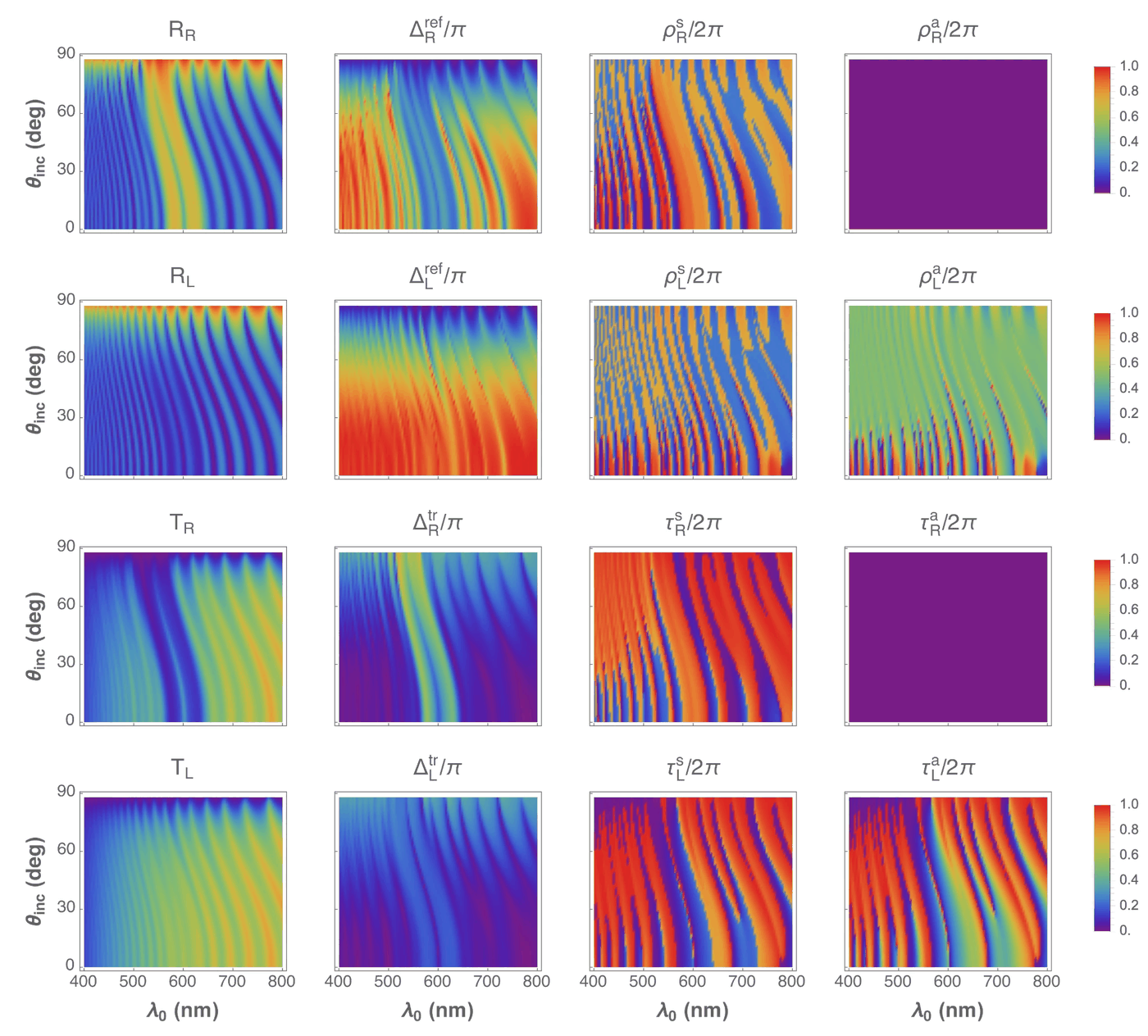}
\end{center}
\caption{Same as Fig.~\ref{Fig3a} except that $N_1=6$ and $N_2=4$.  
}
\label{Fig3d}
\end{figure}

\begin{figure}[!ht]
\begin{center}
\includegraphics[width=\linewidth,height=0.82\textheight,keepaspectratio]{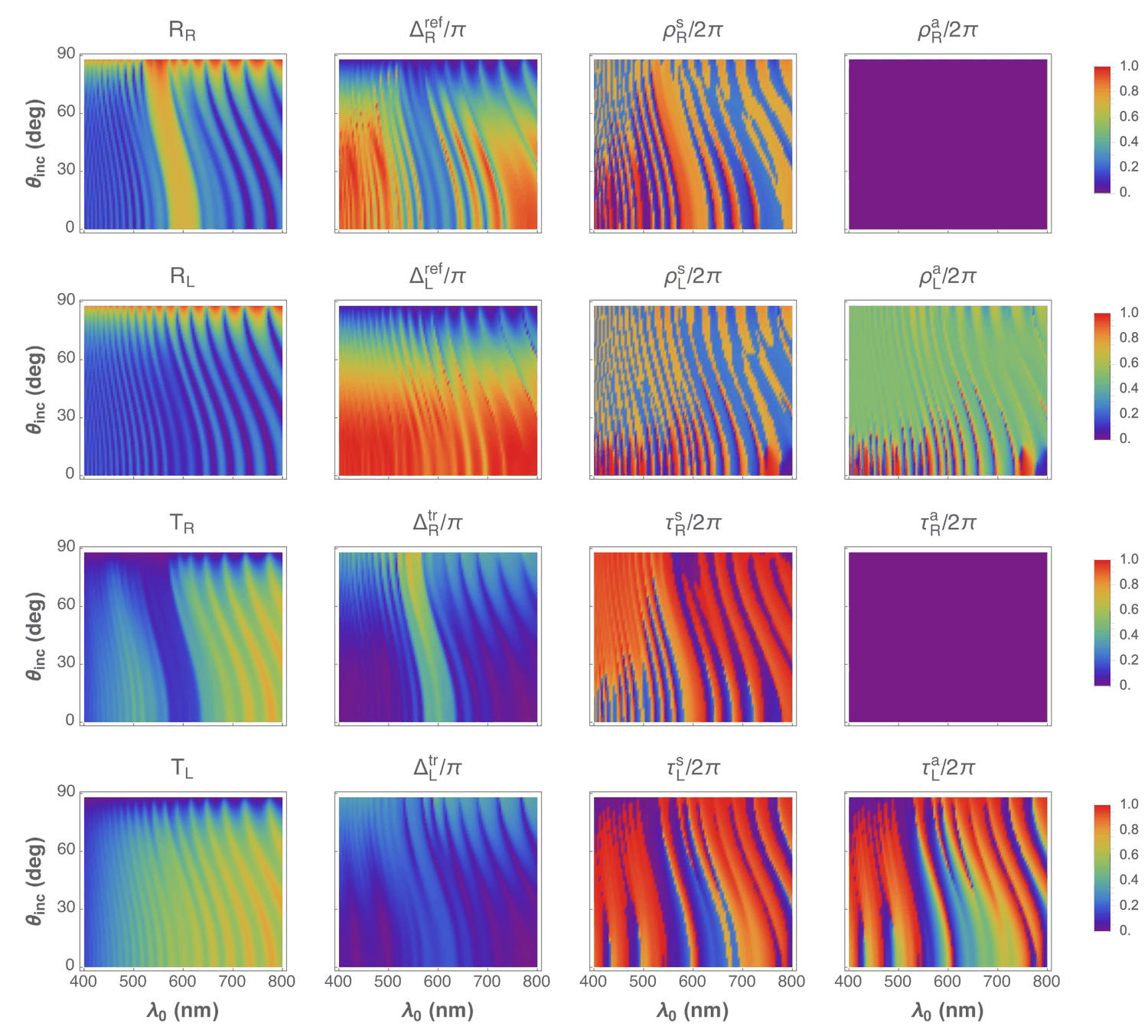}
\end{center}
\caption{Same as Fig.~\ref{Fig3a} except that $N_1=8$ and $N_2=2$.  
}
\label{Fig3e}
\end{figure}

\begin{figure}[!ht]
\begin{center}
\includegraphics[width=\linewidth,height=0.82\textheight,keepaspectratio]{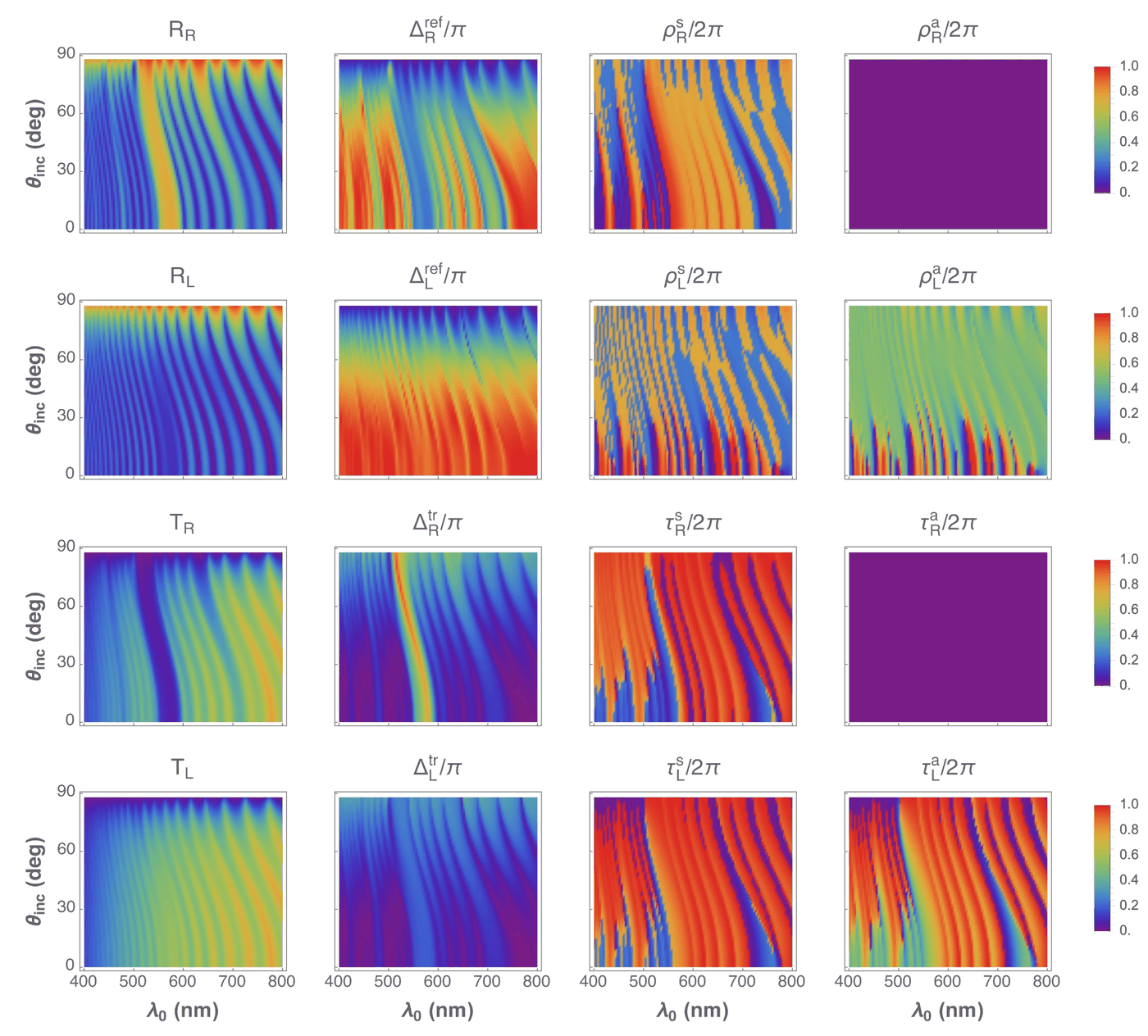}
\end{center}
\caption{Calculated values of 
(1st row) $\RR$, $\Dref_{\rm R}$, $\rho^{\rm s}_{\rm R}$, and $\rho^{\rm a}_{\rm R}$;
(2nd row) $\RL$, $\Dref_{\rm L}$, $\rho^{\rm s}_{\rm L}$, and $\rho^{\rm a}_{\rm L}$;
(3rd row) $\TR$, $\Dtr_{\rm R}$, $\tau^{\rm s}_{\rm R}$, and $\tau^{\rm a}_{\rm R}$; and
(4th row) $\TL$, $\Dtr_{\rm L}$, $\tau^{\rm s}_{\rm L}$, and $\tau^{\rm a}_{\rm L}$
as functions of $\lambdao$ and $\theta\inc$ when $\phi\inc=0^\circ$,
for a stack of $M=5$ CSTFs with
$N_1=N_2=N_3=N_4=N_5=2$, $\twistm{1}=0^\circ$,   $\twistm{2}=45^\circ$,
$\twistm{3}=90^\circ$, $\twistm{4}=135^\circ$, and $\twistm{5}=180^\circ$.
}
\label{Fig4}
\end{figure}

\begin{figure}[!ht]
\begin{center}
\includegraphics[width=\linewidth,height=0.82\textheight,keepaspectratio]{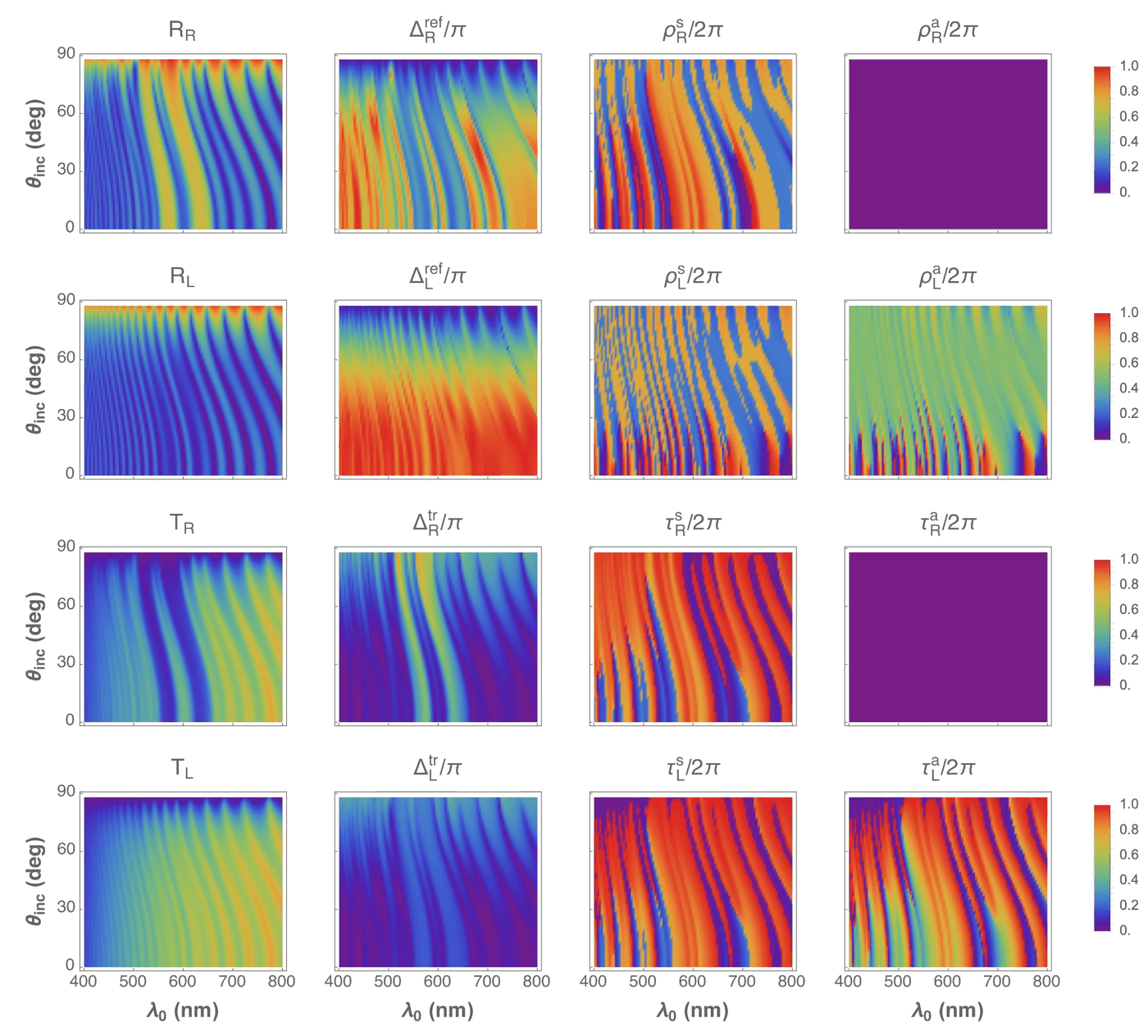}
\end{center}
\caption{Calculated values of 
(1st row) $\RR$, $\Dref_{\rm R}$, $\rho^{\rm s}_{\rm R}$, and $\rho^{\rm a}_{\rm R}$;
(2nd row) $\RL$, $\Dref_{\rm L}$, $\rho^{\rm s}_{\rm L}$, and $\rho^{\rm a}_{\rm L}$;
(3rd row) $\TR$, $\Dtr_{\rm R}$, $\tau^{\rm s}_{\rm R}$, and $\tau^{\rm a}_{\rm R}$; and
(4th row) $\TL$, $\Dtr_{\rm L}$, $\tau^{\rm s}_{\rm L}$, and $\tau^{\rm a}_{\rm L}$
as functions of $\lambdao$ and $\theta\inc$ when $\phi\inc=0^\circ$,
for a stack of $M=3$ CSTFs with
$N_1=3$, $N_2=4$, $N_3=3$, $\twistm{1}=0^\circ$,   $\twistm{2}=90^\circ$,
and $\twistm{3}=0^\circ$.
}
\label{Fig5}
\end{figure}

Five conclusions can be drawn from Figs.~\ref{Fig2a}--\ref{Fig5}.
First, $\taua_{\rm R}\equiv0$ and $\rhoa_{\rm R}\equiv0$ for RCP incidence on a structurally right-handed stack.
The asymmetric geometric phases are then uninformative.
The information beyond the remittances is carried by the geodesic angles and the symmetric geometric phases.

Second, the geodesic angles reveal whether the reflected or the transmitted plane wave is nearly orthogonal to the incident plane wave.
This happens for $\Dtr_{\rm R}$ in the circular Bragg regime and for $\Dref_{\rm L}$ near normal incidence.
The geometric phases are ill-conditioned in those regimes.
They must be interpreted there with care.

Third, the transmission-mode geometric phases for LCP incidence, i.e., for cross-handed incidence, are the most sensitive indicators of twist defects.
They change markedly when twist defects are introduced.
They also change markedly when the location of a twist defect is changed and when twist defects are distributed through the stack.
Meanwhile, $\RL$, $\TL$, and $\Dtr_{\rm L}$ hardly change.

Fourth, the reflection-mode quantities are sensitive to the part of the stack near the front face.
The transmittances are weakly  sensitive to the order of the CSTFs.
Fifth, a $180^\circ$-twist defect has no effect for normal incidence.
For oblique incidence, its effect is weak.

Overall, the geometric phases and the geodesic angles complement the remittances in characterizing the nanoscale architecture of a stack of CSTFs. The sensitivity of the geometric phases to nanoscale architecture should be interpreted with due regard to phase wrapping, the indeterminacy of longitude at the poles of the Poincar\'e sphere, and the magnitudes of the remitted polarization components.

%%%%%%%%%%%%% Figure 2 begins %%%%%%%%%%%%

%%%%%%%%%%%%% Figure 2 ends %%%%%%%%%%%%

 %%%%%%%%%%%%% Figure 3 begins %%%%%%%%%%%%

%%%%%%%%%%%%% Figure 3 ends %%%%%%%%%%%%

 %%%%%%%%%%%%% Figure 4 begins %%%%%%%%%%%%
 %%%%%%%%%%%%% Figure 4 begins %%%%%%%%%%%%

%%%%%%%%%%%%% Figure 5 begins %%%%%%%%%%%%
 %%%%%%%%%%%%% Figure 5 begins %%%%%%%%%%%%

\section{Concluding remarks}\label{sec:cr}

This chapter began with Pancharatnam's comparison of two plane waves of different polarization states.
That comparison yields the geodesic angle and the Pancharatnam phase.
Both quantities emerge naturally on the Poincar\'e sphere.
The Pancharatnam phase is the argument of the overlap of two symmetric Poincar\'e spinors.
It is therefore also called the symmetric geometric phase.
Other choices of the spinor yield other geometric phases.
The double-indexed Poincar\'e spinor delivers two-parameter families of geometric phases.
The asymmetric geometric phase is one of them.

Any two plane waves in free space can be compared through these quantities.
Hence, the incident plane wave can be compared with the reflected and the transmitted plane waves in a thin-film-optics problem.
Reflection-mode and transmission-mode geometric phases and geodesic angles were accordingly formulated for a stack of identical CSTFs with twist defects.
The stack was taken to be illuminated by an LCP or an RCP plane wave.
These quantities were calculated over wide ranges of the free-space wavelength and the angle of incidence.

The calculations show that geometric phases and geodesic angles are sensitive to nanoscale architecture in ways that remittances are not.
Consider a structurally right-handed stack.
For LCP incidence, the transmission-mode geometric phases signal the presence, the location, and the distribution of twist defects.
The LCP remittances hardly change.
The geodesic angles identify the regimes in which the reflected or the transmitted plane wave is nearly orthogonal to the incident plane wave.
The geometric phases are ill-conditioned in those regimes.
The asymmetric geometric phases vanish identically for RCP incidence.
The symmetric geometric phases do not.
Hence, the choice of the spinor matters.
A judicious combination of remittances, geodesic angles, and geometric phases should describe a thin film more richly than remittances alone.

Several avenues of research suggest themselves.
The present calculations should be compared with  spectropolarimetric measurements of geometric phases over wide ranges of the free-space wavelength and the angle of incidence.
Such measurements would extend the single-wavelength, normal-incidence experiments reported so far \cite{Das,Mandal}.
The dependence on the azimuthal angle of the plane of incidence deserves investigation \cite{LakhCBPupdated}.
So do other types of defects \cite{Lakh2024pra}, structurally left-handed and hybrid stacks, and the double-indexed geometric phases with $p\ne1$ \cite{DIGP}.
The sensitivity of geometric phases to nanoscale architecture could be exploited for optical sensing \cite{MLjosab2026}.
It could also be exploited for the inverse problem of inferring the morphology of a thin film from optical measurements.
Finally, geometric phases can be defined from inner products of column vectors in $\mathbb{C}^4$ \cite{Vernon,Cheng}.
Those geometric phases may offer further insight into the electromagnetic response of thin films with architected morphology.

\section*{Acknowledgment}
The authors are grateful to the Evan Pugh University Professorships Endowment at Penn State for ongoing support
of this research.
 
\section*{Appendix A: Effect of a $180^\circ$-twist defect}
\makeatletter\def\@currentlabel{A}\makeatother\label{app:180}
\setcounter{equation}{0}
\renewcommand{\theequation}{A.\arabic{equation}}

Consider a stack of two CSTFs with $\twistm{1}=0$.
Since $\les\#B(\pm\pi)\ris=-\les\#I\ris$, where $\les\#I\ris$ is the 4$\times$4 identity matrix, Eq.~\eqref{Mm2} with $\twistm{2}=\pi$ yields
\begin{equation}
\label{M180}
\les\#M_2\ris=\les\#Q(\phiinc-h\pi)\ris^{N_2}=\les\#Q(\phiinc+\pi)\ris^{N_2}\,.
\end{equation}
The second equality holds because $\les\#Q(\zeta)\ris$ is $2\pi$-periodic in $\zeta$.
In contrast, $\les\#M_2\ris=\les\#Q(\phiinc)\ris^{N_2}$ for $\twistm{2}=0$.
Therefore, a $180^\circ$ twist is a defect only to the extent that $\les\#Q(\phiinc+\pi)\ris$ differs from $\les\#Q(\phiinc)\ris$.

The angle $\zeta$ enters $\les\#Q(\zeta)\ris$ only through the components
$k_x=\ko\sin\thetainc\cos\zeta$ and $k_y=\ko\sin\thetainc\sin\zeta$ of the wave vector.
These components are tangential to the planes $z=$~constant.
Both components change sign when $\zeta$ is replaced by $\zeta+\pi$.
Equation~\eqref{ODE} is obtained by eliminating $e_z(z)$ and $h_z(z)$ from the Maxwell curl equations.
In the process, $k_x$ and $k_y$ enter $\matP$ in only two ways:
\begin{itemize}
\item[(i)] in the products $k_x^2$, $k_xk_y$, and $k_y^2$, all of which are unchanged by $\zeta\to\zeta+\pi$; and
\item[(ii)] in products of $k_x$ or $k_y$ with $\eps_{xz}/\eps_{zz}$, $\eps_{yz}/\eps_{zz}$, $\eps_{zx}/\eps_{zz}$, or $\eps_{zy}/\eps_{zz}$, all of which change sign when $\zeta\to\zeta+\pi$.
\end{itemize}
Here, $\eps_{xz}=\ux\.\=\eps(z,\lambdao)\.\uz$, etc.
Let $\les\#P_{\rm odd}(z;\zeta)\ris$ contain the terms of type (ii).
Then
\begin{equation}
\label{Podd}
\les\#P(z;\zeta+\pi)\ris=\les\#P(z;\zeta)\ris-2\les\#P_{\rm odd}(z;\zeta)\ris\,.
\end{equation}

Two conclusions follow from Eq.~\eqref{Podd}.
\begin{itemize}
\item[(a)] For normal incidence ($\thetainc=0$), $k_x=k_y=0$.
Then $\matP$ does not depend on $\zeta$ at all.
Hence, $\les\#Q(\phiinc+\pi)\ris=\les\#Q(\phiinc)\ris$.
The matrix $\matM$ is then identical to that of the defect-free stack.
Thus, a $180^\circ$ twist is not a defect at any free-space wavelength.

\item[(b)] For oblique incidence, $\les\#Q(\phiinc+\pi)\ris$ differs from $\les\#Q(\phiinc)\ris$ only through $\les\#P_{\rm odd}\ris$.
The terms of $\les\#P_{\rm odd}\ris$ are proportional to $\sin\thetainc$.
They are also proportional to $\eps_{xz}$, $\eps_{yz}$, $\eps_{zx}$, or $\eps_{zy}$.
Equation~\eqref{eps-stack} gives 
\begin{equation}
\uz\.\=\eps(z,\lambdao)\.\uz=\epsa\cos^2\chi+\epsb\sin^2\chi
\end{equation}
and
\begin{equation}
\uz\.\=\eps(z,\lambdao)\.\le\ux\cos\xi_m+\uy\sin\xi_m\ri=\le\epsb-\epsa\ri\sin\chi\cos\chi\,,
\end{equation}
where
\begin{equation}
\xi_m= h\le\frac{\pi z}{\Omega}+\twistm{m}\ri\,.
\end{equation}
Hence, the strength of the $180^\circ$-twist defect vanishes as $\thetainc\to0$.
It also vanishes if $\epsa=\epsb$ or if $\chi\in\left\{0,\pi/2\right\}$.
\end{itemize}

An equivalent viewpoint is also useful.
A rotation by $\pi$ about the $z$ axis reverses the signs of $\eps_{xz}$, $\eps_{yz}$, $\eps_{zx}$, and $\eps_{zy}$.
It leaves the other components of $\=\eps(z,\lambdao)$ unchanged.
Therefore, the $m^{\rm th}$ CSTF with $\twistm{m}=\pi$ is the same as an untwisted CSTF with $\chi$ replaced by $-\chi$.

The same argument applies to a twist defect of any angle $\twistm{2}$.
Since $\les\#B(\zeta-\pi)\ris=-\les\#B(\zeta)\ris$, the two minus signs arising in Eq.~\eqref{Mm2} when $\twistm{2}$ is replaced by $\twistm{2}-\pi$ cancel.
Hence, the matrixes $\les\#M_2\ris$ for the twist angles $\twistm{2}$ and $\twistm{2}-\pi$ differ only in that
$\les\#Q(\phiinc-h\twistm{2})\ris$ in the former is replaced by $\les\#Q(\phiinc-h\twistm{2}+h\pi)\ris$ in the latter.
For normal incidence, $\les\#Q(\zeta)\ris$ does not depend on $\zeta$.
Thus, for normal incidence, a twist defect of angle $\twistm{2}$ is equivalent to one of angle $\twistm{2}-180^\circ$.

\section*{About the authors}
\par\noindent\textbf{Akhlesh Lakhtakia}  is  Evan Pugh University Professor   of Engineering
 Science and Mechanics at The Pennsylvania State University.
 Also a Visiting Professor of Mathematics at the University of Edinburgh, he has been elected a fellow of Optica (formerly Optical Society of America), 
SPIE,  Institute of Physics (UK), American Asso\-ciation for the Advancement of Science, American Physical Society, Institute of Electrical and Electronics Engineers,  Royal Society of  Chemistry,   Royal Society of Arts, and Sigma Xi. He has been designated a Distinguished Alumnus of both of his \textit{almae matres} at the highest level. Awards at Penn State include: Outstanding Research Award, Outstanding Advising Award, Premier Research Award,
Outstanding Teaching Award,  and the Faculty Scholar Medal in Engineering. He received the  SPIE Technical Achievement Award in 2010; the  Walston Chubb Award for Innovation in 2016;   the SPIE Smart Structures and Materials Lifetime Achievement Award,  the  
IEEE Antennas and Propagation Society Distinguished Achievement Award, and  the   Radio Club of America Lifetime Achievement Award in 2022;
 the SPIE Gold Medal in 2024, and the  van~de~Hulst Light-Scattering Award   in 2025. He has served as a Sigma Xi Distinguished Lecturer (2022--25) and a Jefferson Science Fellow at the US State Department (2022--23). His current research interests include electromagnetic scattering, homogenization, surface waves, photovoltaic solar cells, sculptured thin films,   mimumes, engineered biomimicry, and forensic science.
 
\par\noindent\textbf{Abdul Rehman} is a Ph.D. student and research assistant in the Department of Engineering Science and Mechanics at The Pennsylvania State University. He was awarded the Graduate Scholarship for Excellence in Engineering and the Max and Joan Schlienger Graduate Scholarship in Engineering at Penn State in 2023. He is a student member of SPIE, Optica, and IEEE. He has been involved in the technical and professional activities of SPIE and Optica. He served as Vice President (2024–25) and President (2025–26) of the SPIE Student Chapter at Penn State and has been the Media Coordinator of the Optica Thin Films Technical Group since 2025. His current research focuses on the fabrication and optical characterization of nanostructured thin films to investigate the geometric phases of polarized light. His research interests include electromagnetic wave propagation, polarization optics, and plasmonics.

\end{document}